\documentclass[a4paper,11pt]{article}
\usepackage{jheppub} 
\usepackage{lineno}
\usepackage{graphicx}
\usepackage{lipsum}
\usepackage{slashed}
\usepackage{amsmath}
\usepackage[normalem]{ulem}
\usepackage{enumitem}\usepackage{mathtools}
\usepackage{bm}
\usepackage[all]{hypcap}
\usepackage{tikz}
\usepackage{tikz-feynhand}
\usepackage{bbm}
\usepackage{xcolor}
\usepackage{subcaption}
\usepackage[font=footnotesize,labelfont=bf]{caption}
\usepackage{mathabx}
\usepackage{pifont}
\usepackage{multirow}
\usepackage{tablefootnote}
\usepackage{cleveref}
\usepackage{physics}
\usepackage{longtable}
\usepackage{booktabs}
\usepackage{comment}
\usepackage{makecell}
\usepackage{tikz}
\usepackage[compat=1.1.0]{tikz-feynman}
\usepackage{cancel}
\usetikzlibrary{decorations.markings}

\usepackage{tabularx}   
\usepackage{array}     
\usepackage{amssymb}    

\newcommand{\hl}{\hat{\lambda}}          
\newcommand{\hlp}{\hat{\lambda}'}         
\newcommand{\hlpp}{\hat{\lambda}''}       
\newcommand{\bhlpp}{\bar{\hat{\lambda}}''}

\newcommand{\cmark}{\ding{51}}
\newcommand{\Hb}{\slashed{H}}
\newcommand{\Fb}{\cancel{\psi}}

\newcolumntype{Y}{>{\raggedright\arraybackslash}X}
\newcolumntype{C}{>{\centering\arraybackslash}X}

\usetikzlibrary{arrows.meta, decorations.markings}
\tikzset{
  fermion/.style={thick, postaction={decorate, decoration={markings, mark=at position 0.55 with {\arrow{>}}}}},
  scalar/.style={thick, dashed},
  extleg/.style={thick},
}

\tikzset{
    fermion at/.style={draw=black, postaction={decorate},
      decoration={markings, mark=at position #1 with {\arrow{>}}}},
  }

\tikzset{
  external/.style={dashed, thick},
  internal/.style={thick},
  vertex/.style={circle, fill=black, inner sep=1.5pt},
  momentum/.style={-{Latex[length=2.2mm,width=1.6mm]}, thin},
}

\tikzset{
  external/.style={dashed, thick},
  vertex/.style={circle, fill=black, inner sep=1.5pt},
  momentum/.style={-{Latex[length=2.2mm,width=1.6mm]}, thin},
  boson/.style={decorate, decoration={snake, amplitude=1.1mm, segment length=2.6mm, post length=1mm}, thick},
  scalarprop/.style={dashed, double, thick, double distance=1.3pt},
}

\title{
Signs of Perturbative New Physics
}

\author[a]{Guilherme Guedes,} 
\emailAdd{guilherme.guedes@cern.ch}

\author[a]{Matthew McCullough} 
\emailAdd{matthew.mccullough@cern.ch}

\author[b]{and Pablo Olgoso} 
\emailAdd{pablo.olgosoruiz@unipd.it}

\affiliation[a]{Theoretical Physics Department, CERN, 1211 Geneva, Switzerland}

\affiliation[b]{Istituto Nazionale di Fisica Nucleare, Sezione di Padova, Via F. Marzolo 8, 35131 Padova, Italy}

\abstract{Connecting putative new physics clues in the Standard Model Effective Field Theory with their UV origin is of central importance in particle physics. The signs of Wilson coefficients can encode general information about candidate UV universality classes. At dimension-8 dispersion relations may result in positivity bounds.  In this work we show that specific UV universality classes, defined by their field content and couplings, can also be systematically related to Wilson coefficient signs at dimension-6.  For specific Higgs and four-fermion Wilson coefficients we link these IR signs with weakly coupled UV theories at both the tree and one-loop level, in all cases providing physical justifications.}

\begin{document}
\preprint{CERN-TH-2026-300}

\maketitle

\section{Introduction}
As the Higgs era of experimental physics dawned a great effort was undertaken to explore the ways in which measurements of the Higgs' properties can inform us of the possible UV landscape lying beyond.  In large part such studies were undertaken in view of the anticipated experimental precision of the coming years.  Examples include generalised studies correlating Higgs properties with specific BSM scenarios, from supersymmetry to Higgs compositeness \cite{Azatov:2012bz,Carmi:2012in,Alonso:2012px,Falkowski:2013dza,Arvanitaki:2011ck,Arkani-Hamed:2012dcq,Montull:2013mla}.  Contemporaneously it was realised that broader lessons could be learned from the signs of new physics clues, for instance connecting, at tree-level, the question of enhanced Higgs coupling strengths with a general requirement for doubly-charged states to exist in the UV spectrum \cite{Low:2009di,Falkowski:2012vh}.

With the broad HL-LHC experimental programme on the near horizon and a significantly more precise suit of measurements at a future EW and Higgs factory further along it remains to comprehensively understand what we stand to learn, or discover, from future precision measurements.  The natural theoretical framework for contextualising precision measurements is through effective field theory, in particular as applied to the Standard Model (SMEFT).

A fully systematic mapping of all possible BSM scenarios into all SMEFT operators would be challenging, however some global perspective for the range of motivated possibilities for Wilson coefficients (WCs) is nonetheless needed.  For example, global fits of SMEFT to present or anticipated data without any recourse to concrete UV contexts risks to obscure a faithful interpretation of the physics reach on numerous fronts.\footnote{See e.g.\ P. Stangl \href{https://indico.cern.ch/event/1665816/contributions/7311722/attachments/3380954/6071443/26-11_CERN_REI_Stangl.pdf}{`From EFT Interpretation to Reinterpretation'} for a recent clear discussion.}

For instance flat, underconstrained, directions may exist in a global SMEFT fit, seemingly undermining the ability of the precision programme to fully constrain new physics.  However, such flat directions may be red herrings if they do not arise in even the most poorly motivated UV completions without unjustified fine-tuning of UV parameters.  Alternatively it may appear in a global fit that a small number of operators dominate sensitivity to a generic UV physics scale, whereas concrete models may populate these operators with suppressed or vanishing WCs, leaving others to dominate ultimate experimental sensitivity.  One could go on, however it is clear that concrete UV models expose the  limitations of a SMEFT mapping made only through the lens of global fits.

We therefore require a middle ground between specific models and global SMEFT fits.  In this work we attempt to make further headway on providing such a middle ground.  The strategy is to sketch the patterns of WCs that can arise for general classes of UV completions.  These patterns can then be used to understand the consequences of an improved constraint on a WC, or on a family of WCs or, more optimistically, what a hint for a non-vanishing WC may imply regarding the structure of the UV.

\begin{figure}[t]
\begin{center}
\includegraphics[width=.5\textwidth]{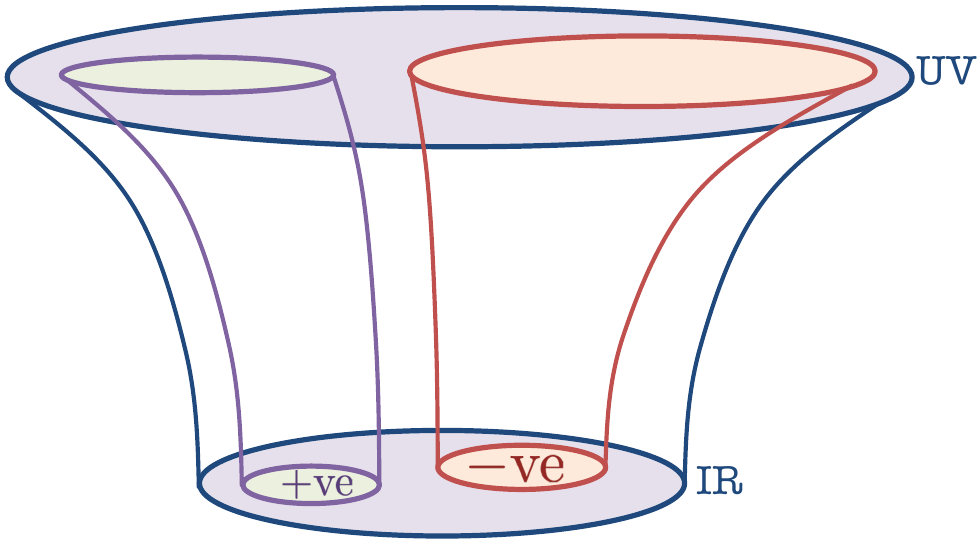} 
\caption{\label{fig:schematic} A schematic of different UV universality classes giving rise to positive (+ve) or negative (-ve) Wilson coefficients in the IR.} 
\end{center}
\end{figure}

For the most part by `pattern' we will mean something like the sign of a WC, or for some linear combination of WCs, and by `class' of UV completion we will mean, for instance, the spin of the UV particles involved and the perturbative order at which they contribute, or a specific coupling structure.  This is sketched in Fig.~\ref{fig:schematic}. Most results will follow from some form of application of dispersion relations.

Our goal is not to perform any one-loop matching computations~\cite{Fuentes-Martin:2022jrf,Carmona:2021xtq,Guedes:2023azv,Guedes:2024vuf}, which would not be possible for the infinite range of possible UV completions of the SM at one-loop. Instead, using dispersion relations we make predictions as to the classes of UV models that can result in specific signs in the IR. Furthermore, this will allow the identification of patterns, such as unexpected zeros and the correlation of the spin of the UV resonances and specific coupling structures with a well-defined parameter space in the SMEFT. See Tabs.~\ref{tab:summaryHiggs} and \ref{tab:summary4fermions} for a summary of the mapping we obtain between IR signs and UV structures. Furthermore, while we have studied weakly-coupled theories, the use of dispersion relations is valid also for strongly-coupled scenarios and so a unified mapping could potentially be developed in the future; see Refs.~\cite{Low:2009di,Falkowski:2012vh,Bellazzini:2016xrt} for considerations on strongly-coupled theories.

This is not the first paper to contribute to this programme.  In addition to the aforementioned papers concerning Higgs physics \cite{Low:2009di,Falkowski:2012vh}, constraints on other aspects of SMEFT parameter space have also been considered \cite{Wells:2015uba,Einhorn:1981cy,Peskin:1990zt,Sundrum:1991rf,Barbieri:2003pr,Hong:2006si,Agashe:2007mc,He:2001tp,Cacciapaglia:2006pk,Englert:2019zmt,McCullough:2023szd}.  In this work we will focus on Higgs (Sec.~\ref{sec:dispsigns}) and four-fermion (Sec.~\ref{sec:fourferm}) operators extending the general mapping to one-loop order in perturbation theory. Finally in Sec.~\ref{sec:conclusions} we conclude with a discussion on interesting directions to continue this programme.

\section{Dispersion relations, zeros and signs at dimension-six}\label{sec:dispsigns}

Let us briefly review the dispersion relations which permit to draw conclusions on the signs of dimension-six coefficients. Consider an elastic 2 to 2 scattering, $ab\rightarrow ab$ in the forward limit, with amplitude $\mathcal{A}^{ab}(s)$. Expanding in the complex $s$-plane around a scale $\mu$, we may rewrite~\cite{Adams:2006sv,Bellazzini:2014waa,Bellazzini:2016xrt,Gu:2020thj,Azatov:2021ygj,Remmen:2022orj}
\begin{equation}
\label{eq:cn_def}
    \mathcal{A}^{ab}(s)=\sum_n c_n (s-\mu^2)^n \qquad c_n=\frac{1}{n!}\frac{\partial^n}{\partial s^n} \mathcal{A}^{ab}(s)\bigg|_{s=\mu^2}\,,
\end{equation}
and through Cauchy's theorem, 
\begin{equation}
\label{eq:contour}
    \frac{1}{2\pi i} \oint ds \frac{\mathcal{A}^{ab}(s)}{(s-\mu^2)^{n+1}} = c_n\,,
\end{equation}
where we omitted IR contributions which are discussed in the context of our calculations in App.~\ref{app:intro}. From the analytic structure of amplitude, the contour integral can be divided into a contribution from the arcs, usually taken to be at infinity, $c^n_\infty$, and the branch cuts along the real-$s$ axis; see for instance Ref.~\cite{Azatov:2021ygj} for a schematic picture of the contours. 
The integral over the branch cuts is given by the sum of discontinuities which, through the optical theorem, can be related to cross-sections, resulting in
\begin{equation}
\label{eq:ndispersion}
    c_n =\int \frac{ds}{\pi s^n} \left( \sigma^{ab} +(-1)^n \sigma^{a\overline{b}}\right)+ c^n_{\infty}\,,
\end{equation}
where $c^n_{\infty}$ is the contribution from the contour at infinity.

This expression has important consequences at dimension-eight, $n=2$. On one hand the integrand is fixed to be a positive quantity since it is a sum of cross-sections; on the other, from the Froissart-Martin bound~\cite{PhysRev.123.1053,PhysRev.129.1432,PhysRev.135.B1375}, the behaviour of the forward amplitude is limited to behave at most as $\mathcal{A}(s)\propto\,
s\,\mathrm{ln}^2(s)$, resulting in $c^{n\geq2}_{\infty}=0$. Therefore the linear combination in the LHS of the equation is fixed to be positive.  For a more detailed review on positivity bounds in the space of EFTs see Refs.~\cite{Remmen:2019cyz,Zhang:2020jyn,Zhang:2021eeo}.

At dimension-six, $n=1$, general positivity bounds cannot be obtained. For the remainder of this paper we will explore the characteristics of the UV theories for which fixed sign conditions can be derived. With $n=1$, Eq.~\eqref{eq:ndispersion} presents a subtraction of two positive quantities.  Assuming for now that the boundary term is zero, three interesting patterns can emerge: \emph{(i)} theories for which one of the cross-sections vanishes, implying a definite sign of the WC; \emph{(ii)} theories where one can show that while both cross-sections exist, one always dominates, implying again a definite sign; \emph{(iii)} theories where both cross-sections are equal, or the integral of the cross-sections is equal, resulting in a vanishing WC.

In this latter case, the zero is non-trivial in the sense that these theories do contribute to the cross-sections of the processes individually. Indeed, we will show that this condition allows for the explanation of unexpected zeros arising in the one-loop matching of multi-field extensions. Using dispersion relations at dimension-eight does not provide this explanatory power; while they can state that the EFT coefficient is $\geq 0$, it can never explain a zero, except if the cross-sections are trivially zero. Furthermore, let us emphasize that these theories with \emph{magic} zeros~\cite{Arkani-Hamed:2021xlp,Craig:2021ksw,DelleRose:2022ygn,Guedes:2024vuf} at dimension-six from the cancellation of $\sigma^{ab} $ and $\sigma^{a\overline{b}}$ will necessarily result in a non-zero dimension-eight coefficient where the cancellation is no longer present.

Finally, there is also a consideration to make on $c^{(1)}_{\infty}$.  While for $n\geq2$ the Froissart-Martin bound allows us to ignore this term, at $n=1$ that is not the case. For perturbative extensions of the SM including only heavy scalars and fermions, at one-loop and in the limit of vanishing SM couplings, we find that the $\mathcal{A}(s)$ growth is weaker than linear in $s$ and therefore the boundary term vanishes in these theories. However, when including heavy vectors this is no longer the case (see Refs.~\cite{Bellazzini:2014waa,Bellazzini:2016xrt} for a more complete discussion on the subject). Indeed, even the tree-level $t$-channel exchange of a heavy vector results in a boundary term, as identified in Refs.~\cite{Low:2009di,Falkowski:2012vh,Gu:2020thj}. We will take this into consideration and compute explicitly $c^{(1)}_{\infty}$.  Further discussion on this topic is delayed to the vector extension subsection.

\subsection{Higgs couplings}
The possibility of a fixed sign for the SMEFT coefficients $c_{\phi\Box}$ (and $c_{\phi D}$) was first explored using dispersion relations in Refs.~\cite{Low:2009di,Falkowski:2012vh}  (see also \cite{Gu:2020thj,Azatov:2021ygj,Remmen:2022orj}). 
Applying Eq.~\eqref{eq:ndispersion} to the scattering of longitudinal EW gauge bosons at dimension-six, one has
\begin{subequations}
\label{eq:WWdispersion}
    \begin{align}
- \left(2 c_{\phi\Box}+c_{\phi D} \right)&= \left. \frac{d \mathcal{A}^{+-} }{ds} \right|_{s=0} =  \int_0^{\infty} \frac{ds}{\pi s} \left( \sigma^{+-} - \sigma^{++} \right) + c_{\infty}\label{eq:WWdispersion1}\,,\\
-c_{\phi D} &= \left. \frac{d \mathcal{A}^{+0^*} }{ds} \right|_{s=0} =  \int_0^{\infty} \frac{ds}{\pi s} \left( \sigma^{+0^*} - \sigma^{+0} \right) + c_{\infty} \label{eq:WWdispersion2}\,,
\end{align}
\end{subequations}
where the superscripts describe whether the charged or neutral Higgs doublet components are being scattered. 

As discussed, nothing can be said in full generality about the sign of the linear combination of EFT coefficients contributing to the left-hand side of Eqs.~\eqref{eq:WWdispersion} (unlike the positivity bounds at dimension-eight). Clearly, if the UV theory has $\sigma^{+-}>\sigma^{++}$ ($\sigma^{+-}<\sigma^{++}$) and $c_\infty =0$, the LHS is fixed to be be positive (negative)\footnote{To keep the notation light, comparisons between cross sections refer to their integrated values.
}.  Focusing on tree-level effects, Refs.~\cite{Low:2009di,Falkowski:2012vh} identified UV extensions with charge-2 scalars as the only possible cases where the linear combination $(2c_{\phi\Box}+c_{\phi D})$ could be positive\footnote{We have translated the combination of coefficients used in those works to the Warsaw basis~\cite{Grzadkowski:2010es}.} given that they are the only UV theories which have $\sigma^{++}\neq0$. At tree-level one can equivalently understand this result as identifying UV scenarios that contribute to the amplitude through the $s$-channel ($\sigma^{+-}\neq0$) or $u$-channel ($\sigma^{++}\neq0$).

In the remainder of this section we extend these results to include weakly-coupled theories whose leading contributions to the relevant scatterings arise only at one-loop order. While not as straightforward as the tree-level case, we will follow a similar approach.  We identify which UV theories generate the one-loop diagrams that contribute to $\sigma^{+-}$ and $\sigma^{++}$. In cases where a SM extension contributes to both cross-sections, we will, when possible, discern which of them dominates and can therefore result in a specific sign. Information on both $\sigma^{+-}$ and $\sigma^{++}$ can be obtained from $\mathcal{A}^{+-}$ given that~\cite{Low:2009di}:
\begin{equation}
    \left. \text{Disc}{\mathcal{A}^{+-}(s)}\right|_{s>0} = (2\mathrm{i}) s \sigma^{+-}\,, \qquad
     \left. \text{Disc}{\mathcal{A}^{+-}(s)}\right|_{s<0} = (-2\mathrm{i}) |s| \sigma^{++}(-s) \,.
\end{equation}  

Throughout this work, we focus on one-loop contributions generated by new physics interactions, in the limit of vanishing SM couplings. A consistent treatment of the loop expansion requires including the one-loop EFT contribution to the left-hand side of Eq.~\eqref{eq:ndispersion}. In the considered limit this contribution reduces to operators of dimension $\geq 8$, since all non-SM interactions begin at dimension-6.\footnote{With the exception of the Weinberg operator which is, in any case, too suppressed to be relevant here.} We comment on these in App.~\ref{app:intro}.

At one-loop there are many possible UV theories that can contribute, thus to make the analysis tractable we will divide our exploration by the spin of the UV states and whether they couple linearly to the SM, i.e.\ whether the UV theory contains couplings which involve only one BSM field.

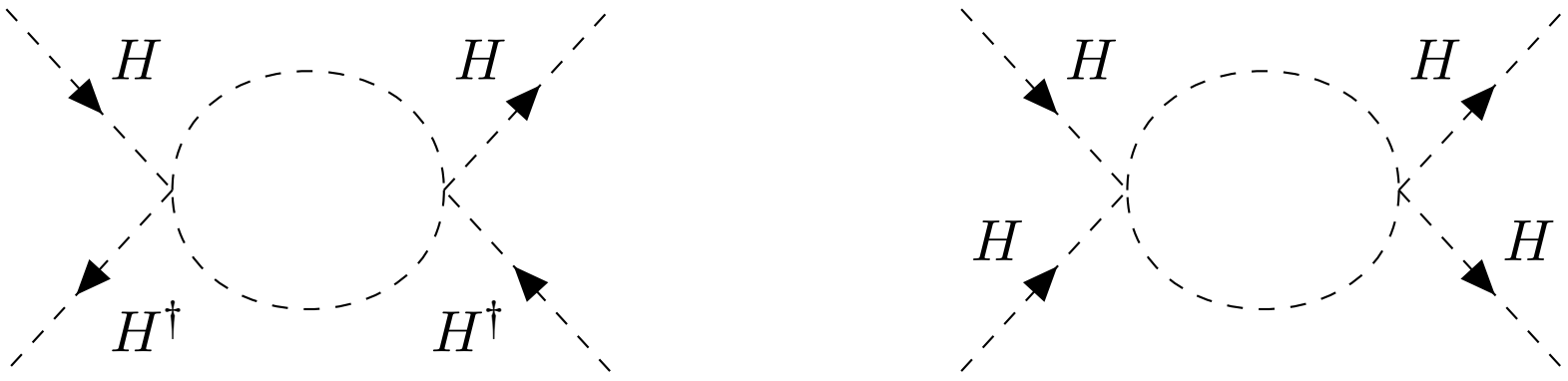
\begin{figure}
    \centering
   \begin{tikzpicture}
  \begin{feynman}
    \vertex (tl) at (-2,  1.2);
    \vertex (bl) at (-2, -1.2);
    \vertex (tr) at ( 2,  1.2);
    \vertex (br) at ( 2, -1.2);
    \vertex (l)  at (-0.9, 0);
    \vertex (r)  at ( 0.9, 0);

    \diagram*{
      (tl) -- [charged scalar, edge label=\(H\)] (l),
      (l)  -- [charged scalar, edge label=\(H^\dagger\)] (bl) ,
      (l)  -- [scalar, half left, looseness=1.5] (r),
      (r)  -- [scalar, half left, looseness=1.5] (l),
      (r)  -- [charged scalar, edge label=\(H\)] (tr),
     (br)  -- [charged scalar, edge label=\(H^\dagger\)] (r) ,
    };
  \end{feynman}
\end{tikzpicture}
  \hspace{2cm}
\begin{tikzpicture}
  \begin{feynman}
    \vertex (tl) at (-2,  1.2);
    \vertex (bl) at (-2, -1.2);
    \vertex (tr) at ( 2,  1.2);
    \vertex (br) at ( 2, -1.2);
    \vertex (l)  at (-0.9, 0);
    \vertex (r)  at ( 0.9, 0);

    \diagram*{
      (tl) -- [charged scalar, edge label=\(H\)] (l),
     (bl)  -- [charged scalar, edge label=\(H\)] (l)  ,
      (l)  -- [scalar, half left, looseness=1.5] (r),
      (r)  -- [scalar, half left, looseness=1.5] (l),
      (r)  -- [charged scalar, edge label=\(H\)] (tr) ,
     (r)  -- [charged scalar, edge label=\(H\)] (br) ,
    };
  \end{feynman}
\end{tikzpicture}
    \caption{Topologies contributing to $H H^{(\dagger)}$ scattering proportional to quartic couplings.}
    \label{fig:scalartopologies}
\end{figure}

\subsubsection*{Granada scalars}
Let us start by considering what happens with scalars which have a linear coupling to the SM, henceforth referred to as Granada scalars, as they are present in the tree-level SMEFT dictionary, also known as the Granada dictionary~\cite{deBlas:2017xtg}. These UV extensions result in a tree-level correction to the SM (not necessarily in Higgs couplings), making them phenomenologically interesting. In the limit of vanishing SM couplings, their one-loop contributions to Higgs couplings are given in Tab.~\ref{tab:scalars}.
\clearpage

{
\setlength{\tabcolsep}{6pt}
\setlength{\LTleft}{0pt plus 1fill}
\setlength{\LTright}{0pt plus 1fill}
\setlength{\defaultaddspace}{5pt}
\begin{longtable}{@{} l c c @{}}
\toprule
Representation
  & $16\pi^2 M^2\,\bigl(2c_{\phi\Box}+c_{\phi D}\bigr)$
  & $16\pi^2 M^2\, c_{\phi D}$ \\
\midrule
\endfirsthead
\toprule
Representation
  & $16\pi^2 M^2\,\bigl(2c_{\phi\Box}+c_{\phi D}\bigr)$
  & $16\pi^2 M^2\, c_{\phi D}$ \\
\midrule
\endhead
\bottomrule
\endlastfoot
$S \sim (1,1,0)$
  & $-\dfrac{\lambda_S^2}{3}$
  & 0 \\
\addlinespace
$S_1 \sim (1,1,1)$
  & $-\dfrac{\hl_{S_1}^2}{6}$
  & 0 \\
\addlinespace
$S_2 \sim (1,1,2)$
  & $-\dfrac{\hl_{S_2}^2}{6}$
  & 0 \\
\addlinespace
$\varphi \sim (1,2,\tfrac{1}{2})$
  & $-\dfrac{\hlp_\varphi{}^2 + 2\hl_\varphi\hlp_\varphi + 2\hl_\varphi^2
        + 18\,\lambda_\varphi\bar\lambda_\varphi - 8\,\bhlpp_\varphi\hlpp_\varphi}{6}$
  & $-\dfrac{\hlp_\varphi{}^2 - 4\,\bhlpp_\varphi\hlpp_\varphi}{6}$ \\
\addlinespace
$\Xi \sim (1,3,0)$
  & $-\lambda_\Xi^2$
  & 0 \\
\addlinespace
$\Xi_1 \sim (1,3,1)$
  & $-\dfrac{3\,\lambda_{\Xi_1}^2 + \lambda_{\Xi_1}'^{\,2}}{24}$
  & $-\dfrac{\lambda_{\Xi_1}'^{\,2}}{12}$ \\
\addlinespace
$\Theta_1 \sim (1,4,\tfrac{1}{2})$
  & $\dfrac{64\,\hlpp_{\Theta_1}\bhlpp_{\Theta_1}
        - 15\,\hlp_{\Theta_1}{}^2 - 12\,\hl_{\Theta_1}^2}{18}$
  & $\dfrac{16\,\hlpp_{\Theta_1}\bhlpp_{\Theta_1}
        - 15\,\hlp_{\Theta_1}{}^2
        - 18\,\lambda_{\Theta_1}\bar\lambda_{\Theta_1}}{9}$ \\
\addlinespace
$\Theta_3 \sim (1,4,\tfrac{3}{2})$
  & $\dfrac{72\,\lambda_{\Theta_3}\bar\lambda_{\Theta_3}
        - 4\,\hl_{\Theta_3}^2 - 5\,\hlp_{\Theta_3}{}^2}{6}$
  & $\dfrac{18\,\lambda_{\Theta_3}\bar\lambda_{\Theta_3}
        - 5\,\hlp_{\Theta_3}{}^2}{3}$ \\
\addlinespace
$\omega_1 \sim (3,1,-\tfrac{1}{3})$
  & $-\dfrac{\hl_{\omega_1}^2}{2}$
  & 0 \\
\addlinespace
$\omega_2 \sim (3,1,\tfrac{2}{3})$
  & $-\dfrac{\hl_{\omega_2}^2}{2}$
  & 0 \\
\addlinespace
$\omega_4 \sim (3,1,-\tfrac{4}{3})$
  & $-\dfrac{\hl_{\omega_4}^2}{2}$
  & 0 \\
\addlinespace
$\Pi_1 \sim (3,2,\tfrac{1}{6})$
  & $-\dfrac{2\,\hl_{\Pi_1}^2 + 2\,\hl_{\Pi_1}\hlp_{\Pi_1} + \hlp_{\Pi_1}{}^2}{2}$
  & $-\dfrac{\hlp_{\Pi_1}{}^2}{2}$ \\
\addlinespace
$\Pi_7 \sim (3,2,\tfrac{7}{6})$
  & $-\dfrac{2\,\hl_{\Pi_7}^2 + 2\,\hl_{\Pi_7}\hlp_{\Pi_7} + \hlp_{\Pi_7}{}^2}{2}$
  & $-\dfrac{\hlp_{\Pi_7}{}^2}{2}$ \\
\addlinespace
$\zeta \sim (3,3,-\tfrac{1}{3})$
  & $-\dfrac{3\,\hl_\zeta^2 + \hlp_\zeta{}^2}{2}$
  & $-\hlp_\zeta{}^2$ \\
\addlinespace
$\Omega_1 \sim (6,1,-\tfrac{1}{3})$
  & $-\hl_{\Omega_1}^2$
  & 0 \\
\addlinespace
$\Omega_2 \sim (6,1,\tfrac{2}{3})$
  & $-\hl_{\Omega_2}^2$
  & 0 \\
\addlinespace
$\Omega_4 \sim (6,1,-\tfrac{4}{3})$
  & $-\hl_{\Omega_4}^2$
  & 0 \\
\addlinespace
$\Upsilon \sim (6,3,-\tfrac{1}{3})$
  & $-\bigl(3\,\hl_\Upsilon^2 + \hlp_\Upsilon{}^2\bigr)$
  & $-2\,\hlp_\Upsilon{}^2$ \\
\addlinespace
$\Phi \sim (8,2,\tfrac{1}{2})$
  & $-\dfrac{8\bigl(\hl_\Phi^2 + 2\,\hl_\Phi\hlp_\Phi + 2\,\hlp_\Phi{}^2
        - 16\,\hlpp_\Phi\bhlpp_\Phi\bigr)}{3}$
  & $-\dfrac{16\bigl(\hlp_\Phi{}^2 - 4\,\hlpp_\Phi\bhlpp_\Phi\bigr)}{3}$ \\[14pt]\hline
\caption{One-loop matching contributions to $2c_{\phi\Box}+c_{\phi D}$ and $c_{\phi D}$ for heavy scalars interacting linearly with the SM. All entries are rescaled by $1/(16\pi^2 M^2)$, with $M$ the mass of the heavy field. The coupling definitions follow from Ref.~\cite{Gargalionis:2024jaw} except for $\hat{\lambda}''_{\varphi}$, which is the coupling for the operator $(\varphi^\dagger \cdot \phi )^2+$h.c., not present in that reference.}
\label{tab:scalars}
\end{longtable}}

For simplicity, in Tab.~\ref{tab:scalars} the linear couplings to the Higgs that generate $c_{\phi\Box}$ and $c_{\phi D}$ at tree-level have been set to zero since the resulting sign as already been discussed. What remains are pure loop-level contributions which generate $2c_{\phi\Box}+c_{\phi D}$ with a definite negative sign, up to the terms involving $\lambda^{''}_{\Theta1}$, $\lambda_{\Theta3}$, $\lambda^{\prime\prime}_{\Phi}$ and $\hat{\lambda}_{\varphi}''$. As hinted at before, these cases can be understood as they are the only instances where a contribution to $\sigma^{++}$ is generated.\footnote{All purely scalar extensions result in $c_{\infty}=0$.} The involved couplings correspond specifically to an interaction of the form $(\phi \phi)(SS)$ or $(\phi \phi) (\phi S)$, with $\phi$ the Higgs doublet and $S$ a generic BSM scalar, rather than the more universal unavoidable coupling $(\phi^\dagger \phi)(S^\dagger S)$, suggesting a common origin for the non-zero $\sigma^{++}$.

Indeed, at one-loop, the topology that contributes to the $2\rightarrow2$ scattering can either be the left or right diagram of Fig.~\ref{fig:scalartopologies}.  The left occurs when the theory has a coupling of the form $(\phi^\dagger \phi)(S^\dagger S)$ and the right when the coupling present is of the form $\phi \phi S S+\mathrm{h.c.}$ (or $\phi \phi\phi S+\mathrm{h.c.}$). The left diagram has a discontinuity for $s>0$ and the right for $s<0$. As such, the unavoidable quartic from any scalar extension $(\phi^\dagger \phi)(S^\dagger S)$ always results in a negative sign for $(2c_{\phi\Box}+c_{\phi D})$ and the rarer $(\phi \phi)(SS)$ coupling results in positive $(2c_{\phi\Box}+c_{\phi D})$. Within the Granada scalars, only $\Theta_1$, $\Theta_3$, $\Phi$ and $\varphi$ possess the latter coupling structure, which results in the observed positive contribution. These results can also be understood by observing that, similarly to the tree-level conclusion, a charge-2 state is being exchanged, in this case a two-particle state. 
This exercise shows that specific coupling structures in the UV lead to definite signs (positive or negative) in the IR. As the table shows, the conclusions drawn for the linear combination $(2c_{\phi\Box}+c_{\phi D})$ hold for $c_{\phi D}$ as well.

Furthermore, note that every coupling that results in a positive sign in $(2c_{\phi\Box}+c_{\phi D})$ also contributes to $c_{\phi D }$, implying the UV violates custodial symmetry. One could then be tempted to deduce a negativity statement on  $c_{\phi\Box}$ in the limiting case that custodial symmetry is preserved in the UV. However this only holds for one coupling and one field at a time. Considering a multi-field custodially symmetric UV model, such as $\Xi + \Xi_1$, with couplings $\kappa^2_\Xi = 2\kappa^2_{\Xi1}$, results in $c_{\phi D} = 0$ (at tree-level) and a positive $c_{\phi\Box}$. This is not surprising as the model contains a charge-2 scalar and therefore the dispersion relation should not result in a definite sign coefficient.

At a first glance at Tab.~\ref{tab:scalars}, some results might look like they have no definite sign since they are the product of two couplings, for instance in the case of $\Pi_1$ and $\Pi_7$. However, in these and every other instance, the result can be rewritten in the form of a square that makes the sign explicit.

\subsubsection*{Scalars beyond Granada}
The single-field extensions of the Granada dictionary provided us with a finite set of extensions where we could infer, by explicit computation, the expected sign of the WCs. Moving beyond linear, single-field extensions, an infinite set of UV extensions becomes possible, rendering the predictions from dispersion relations even more useful. When dealing with multi-field extensions, their masses will be considered to be degenerate here. In the end of the section we will comment on which conclusions hold for arbitrary mass configurations.

\begin{figure}[t]
    \centering
   
    \tikzset{
      boxint/.style={thick},
      boxvtx/.style={circle, fill=black, inner sep=1.5pt},
      boxleg/.style={dashed, thick, postaction={decorate},
        decoration={markings, mark=at position #1 with {\arrow{Stealth}}}},
    }

    \begin{subfigure}[b]{0.32\textwidth}
    \centering
    \begin{tikzpicture}[scale=0.85]
      \coordinate (A) at (-1, 1);   
      \coordinate (B) at ( 1, 1);   
      \coordinate (C) at ( 1,-1);   
      \coordinate (D) at (-1,-1);   
      \draw[boxint] (A) -- (B);
      \draw[boxint] (B) -- (C);
      \draw[boxint] (C) -- (D);
      \draw[boxint] (D) -- (A);
     
      \draw[boxleg=0.55] (-2.2, 2.2) -- (A);
      \draw[boxleg=0.45] (D) -- (-2.2,-2.2);
      \draw[boxleg=0.55] (B) -- ( 2.2, 2.2);
      \draw[boxleg=0.45] ( 2.2,-2.2) -- (C);
      \foreach \p in {A,B,C,D} \node[boxvtx] at (\p) {};
      \node[anchor=south east, inner sep=1.5pt] at (-2.2, 2.2) {$H$};
      \node[anchor=north east, inner sep=1.5pt] at (-2.2,-2.2) {$H^{\dagger}$};
      \node[anchor=south west, inner sep=1.5pt] at ( 2.2, 2.2) {$H$};
      \node[anchor=north west, inner sep=1.5pt] at ( 2.2,-2.2) {$H^{\dagger}$};
    \end{tikzpicture}
    \caption{}
    \label{fig:box-planar}
    \end{subfigure}
    \hfill   
    \begin{subfigure}[b]{0.32\textwidth}
    \centering
    \begin{tikzpicture}[scale=0.85]
      \coordinate (A) at (-1, 1);   
      \coordinate (B) at ( 1, 1);   
      \coordinate (C) at ( 1,-1);   
      \coordinate (D) at (-1,-1);   
      \draw[boxint] (A) -- (B);
      \draw[boxint] (C) -- (D);
      \draw[boxint] (A) -- (C);
      \draw[boxint] (B) -- (D);
      
      \draw[boxleg=0.55] (-2.2, 2.2) -- (A);
      \draw[boxleg=0.45] (D) -- (-2.2,-2.2);
      \draw[boxleg=0.55] (B) -- ( 2.2, 2.2);
      \draw[boxleg=0.45] ( 2.2,-2.2) -- (C);
      \foreach \p in {A,B,C,D} \node[boxvtx] at (\p) {};
      \node[anchor=south east, inner sep=1.5pt] at (-2.2, 2.2) {$H$};
      \node[anchor=north east, inner sep=1.5pt] at (-2.2,-2.2) {$H^{\dagger}$};
      \node[anchor=south west, inner sep=1.5pt] at ( 2.2, 2.2) {$H$};
      \node[anchor=north west, inner sep=1.5pt] at ( 2.2,-2.2) {$H^{\dagger}$};
    \end{tikzpicture}
    \caption{}
    \label{fig:box-crossed}
    \end{subfigure}
    \hfill   
    \begin{subfigure}[b]{0.32\textwidth}
    \centering
    \begin{tikzpicture}[scale=0.85]
      \coordinate (A) at (-1, 1);   
      \coordinate (B) at ( 1, 1);   
      \coordinate (C) at ( 1,-1);   
      \coordinate (D) at (-1,-1);   
      \draw[boxint] (A) -- (D);
      \draw[boxint] (B) -- (C);
      \draw[boxint] (A) -- (C);
      \draw[boxint] (B) -- (D);
     
      \draw[boxleg=0.55] (-2.2, 2.2) -- (A);
      \draw[boxleg=0.45] (D) -- (-2.2,-2.2);
      \draw[boxleg=0.55] (B) -- ( 2.2, 2.2);
      \draw[boxleg=0.45] ( 2.2,-2.2) -- (C);
      \foreach \p in {A,B,C,D} \node[boxvtx] at (\p) {};
      \node[anchor=south east, inner sep=1.5pt] at (-2.2, 2.2) {$H$};
      \node[anchor=north east, inner sep=1.5pt] at (-2.2,-2.2) {$H^{\dagger}$};
      \node[anchor=south west, inner sep=1.5pt] at ( 2.2, 2.2) {$H$};
      \node[anchor=north west, inner sep=1.5pt] at ( 2.2,-2.2) {$H^{\dagger}$};
    \end{tikzpicture}
    \caption{}
    \label{fig:box-variant3}
    \end{subfigure}

\caption{One-loop diagrams with the box-topology for $HH^{\dagger}\to HH^{\dagger}$ scattering. Dashed lines are the external scalars ($H$/$H^{\dagger}$), with arrows indicating particle/antiparticle flow; solid lines are the internal propagators, which can be any spin particle, heavy or light.}
\label{fig:box-all}
\end{figure}
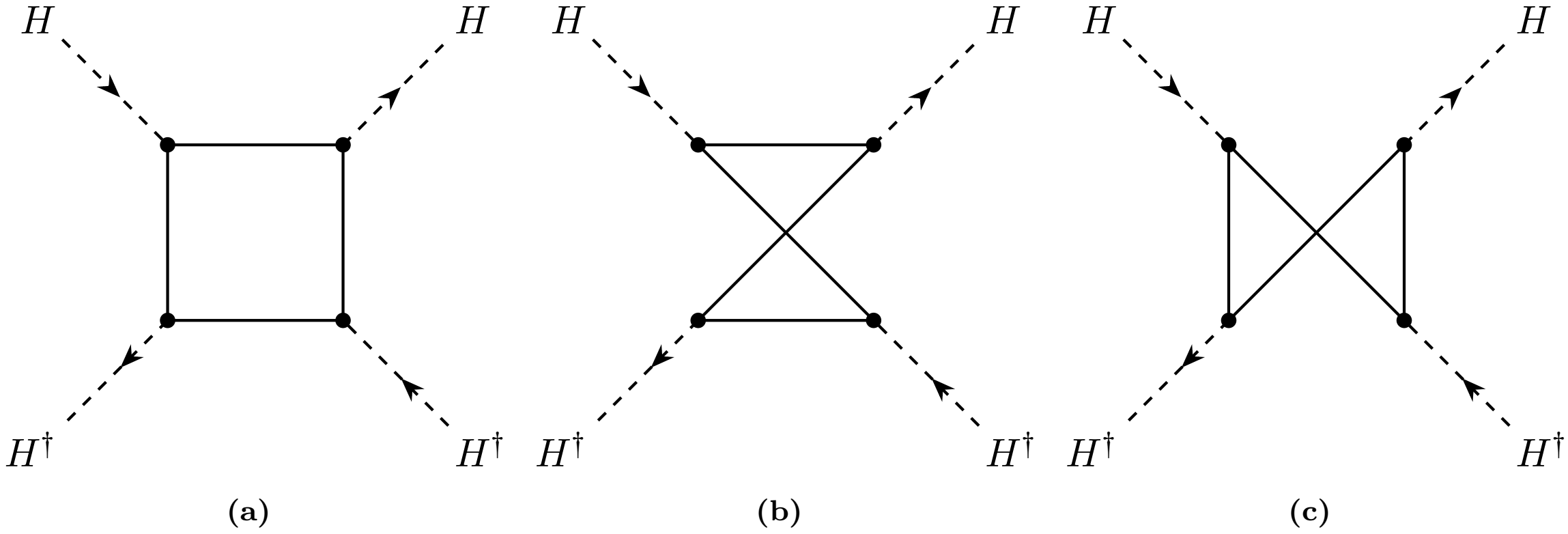

To extend the arguments to these multi-field models, new topologies must be taken into account. Let us consider a non-linear trilinear coupling, schematically $\phi S_i S_j$, where $S_i$ are heavy scalars and $i$ runs over the different heavy species or flavours; note that there cannot exist a trilinear coupling $\phi S_i S_i$ from gauge invariance. The contribution to the four Higgs scattering arises through a box diagram, Fig.~\ref{fig:box-all}. Once again, different diagrams can be associated with specific signs given their contributions to $\sigma^{+-}$ or $\sigma^{++}$. 

Starting off with 2-scalar extensions of the SM, the only models that can contribute to the crossed diagrams (b) and (c) from Fig.~\ref{fig:box-all} are those which include a real scalar.\footnote{In these diagrams a propagator connects the same external field, meaning that for a 2-field extension the propagator cannot carry a conserved quantum number.} The crossed diagrams are the only ones that contribute to $\sigma^{++}$. One could imagine that this means that extensions with real scalars can have any sign. However, even in this case, the sum of contributions always yields $\sigma^{+-}>\sigma^{++}$, such that for any 2-scalar extension (with same masses), $2c_{\phi\Box}+c_{\phi D}$ is negative when arising only from a box diagram.

To prove this result, consider a 2-scalar extension, with a real, $S_R$, and a complex scalar, $S_C$, interacting with the Higgs through $\kappa\, T^{iC_jR_k}\, \phi_i S_{C_j} S_{R_k}+\mathrm{h.c.}\,$, with $T$ denoting the unspecified Clebsch-Gordan coefficient responsible for the gauge contraction. The integrated discontinuities associated with each diagram of Fig.~\ref{fig:box-all} read:
\begin{subequations}
\label{eq:resultsdiagbox}
\begin{align}
    A_{ij}=& \frac{|\kappa|^4}{60 M^6} (T_{i C_1 R_1} T^*_{i C_1 R_2} T^*_{j C_2 R_1} T_{jC_2 R_2} ) + (i\leftrightarrow j ))\,,\qquad A_{i\bar{j}}=0\,,\label{eq:Aij}\\
    B_{ij}=&0\,,\qquad B_{i\bar{j}} = \frac{|\kappa|^4}{60 M^6}(T_{i C_1 R_1} T^*_{i C_1 R_2} T_{j C_2 R_1} T^*_{jC_2 R_2} ) \,,\\
    C_{ij} =&\, C_{i\bar{j}} = \frac{|\kappa|^4}{45 M^6}(T_{i C_1 R_1} T^*_{i C_2 R_2} T_{j C_2 R_1} T^*_{jC_1 R_2} )\,,
\end{align}
\end{subequations}
where $A_{ij}$ corresponds to contribution to $\int ds/(\pi s) \sigma^{ij}$ from diagram (a), and $ij$ are the Higgs components being scattered. Noting that the WC can be given by $\int ds/(\pi s)(\sigma^{ij} - \sigma^{i\bar{j}})$, the positivity of this expression is ensured by 
\begin{align}
    &T_{i C_1 R_1} T^*_{i C_1 R_2}  (T^*_{j C_2 R_1} T_{jC_2 R_2} - c.c.)  \nonumber\\
    &=T_{i C_1 R_1} T^*_{i C_1 R_2}  T^*_{j C_2 [ R_1} T_{jC_2 R_2 ]} \nonumber\\
    &=T_{i C_1 [R_1} T^*_{i C_1 R_2 ]}  T^*_{j C_2 [ R_1} T_{jC_2 R_2 ]} \geq 0\,,
    \label{eq:condition}
\end{align}
which holds in general if $i=j$. The scattering of the same elements in the Higgs doublet corresponds to the $+-$ scattering in Eq.~\eqref{eq:WWdispersion1}, implying that $(2c_{\phi\Box}+c_{\phi D})\leq0$. On the other hand, $i\neq j$ recovers the scattering of Eq.~\eqref{eq:WWdispersion2} and therefore, $c_{\phi D}$ does not have in general a fixed sign. Note that the trilinear coupling does not exist if the two heavy scalars are real, so this concludes the 2-field exploration.

Going beyond 2-field extensions, it is no longer necessary for a real scalar to be present to generate diagram b) of Fig.~\ref{fig:box-all}. Instead a mixture of different couplings can be at play and generate all diagrams in multiple-field extensions. In particular, and in what will be a common theme throughout the paper, the generation of the crossed box-diagrams b) and c) requires that the propagator of one of the heavy fields connects two couplings involving $\phi$, contrary to diagram a), where the propagator connects couplings with $\phi$ and $\phi^\dagger$.  This means the heavy scalar is either real or a coupling structure of the type $S_1 S_2 \phi + S_1^\dagger S_3 \phi$ exists, with the latter implying at least a 3-field extension.

We can see this from symmetry arguments. In order to generate a positive WC, we need to generate $\sigma^{++}$, which only obtains a contribution from the crossed diagrams. Considering the $y_1 S_1 S_2 \phi$ coupling (with $S_{1,2}$ complex for now), we may interpret $y_1$ as the spurion of a $\mathrm{U}(1)_{\phi}$ symmetry of the free Lagrangian, where a non vanishing $\sigma^{++}$ requires a process $\phi\phi\rightarrow X$ which breaks Higgs number by two units $\Delta\phi=2$. The process $\phi\phi\to X$, with $X$ a multi-particle heavy state, has to exist at tree-level proportional to $y_{NP}^2$ (any trilinear new physics coupling) for $\sigma^{++}$ to exist at one-loop. In our toy theory, there is no $y_1^2$ tree-level contribution (only $y_1y_1^*$), and therefore the crossed diagrams and thus $\sigma^{++}$ cannot be generated.

They can be generated at higher-orders in the spurion, such as $y_1^3y_1^\dagger$, which corresponds to a higher-loop contribution to the WC.
If we instead had a second coupling $y_2 S_1^\dagger S_3 \phi$ or if $S_1$ was real, then $\phi\phi\rightarrow X$ could be mediated at $\mathcal{O}(y_1y_2)$, or $\mathcal{O}(y_1^2)$, which could therefore result in $\Delta\phi=2$ at tree-level and consequently generate the crossed diagrams and $\sigma^{++}$ at one loop.

Since the presence of the crossed box-diagrams will be necessary for $\sigma^{++}\neq0$, throughout this text it is useful to divide the UV scenarios which can generate them according to whether they can break `Higgs number' by two units $\Delta \phi=2$ at tree-level (proportional to two couplings) and those in which this breaking occurs at higher coupling powers, resulting in at least a two-loop WC.

In order to explore these theories without having to introduce several new couplings, let us take a more general approach and introduce the coupling of the Higgs with an arbitrary number of real scalars with flavour indices,\footnote{This does not contradict the statement that the trilinear coupling of the Higgs with two scalars does not exist with two real scalars, since in this general approach one can write the field components explicitly, with any complex scalar decomposed into its two real components.} $T^{ab} \phi S^a S^b$, where $T^{ab}$ includes the coupling and the Clebsch-Gordan contracting the Higgs and the heavy flavours $a$ and $b$.

Under the $O(N)$ flavor symmetry respected by the free Lagrangian in the mass degenerate limit and in the absence of gauge interactions we can assign a spurious transformation to the coupling matrix, $T\to U T U^T$. The loop-structure of the diagrams a) and b) further fixes the form of the resulting invariants to be:
\begin{align}
    A^{ij} \,&\propto\,\mathrm{Tr}[T T^* T T^*]\,,  \\
    B^{i\bar{j}}\, &\propto\, \mathrm{Tr}[T T^T (T^*)^T T^*]\,,
\end{align}
where $\mathrm{Tr}$ denotes a trace in flavor space. Since $T T^*$ corresponds to a positive semi-definite, Hermitian matrix, the flavor traces will result in real, positive values. The discontinuities associated to this general theory are the same as in Eqs.~\eqref{eq:resultsdiagbox}, with an extra factor of 2 from the fact that $T$ is symmetric in the exchange of the corresponding indices (since the scalars are now real). Therefore, using the condition from Eq.~\eqref{eq:condition} the arguments above hold and, all-in-all,  $(2c_{\phi\Box}+c_{\phi D})\leq0$ for \emph{any} mass-degenerate scalar extension which contributes only through box diagrams.

\paragraph{More than one coupling} Of further interest is to consider what happens when, besides the trilinear coupling introduced before, heavy scalars also interact with the Higgs through the quartic coupling $\lambda_{ij} \phi^\dagger\phi S_i S_j$,\footnote{We do not consider a quartic coupling of the form $\phi\phi S_iS _j$ + h.c., since this has already been shown to produce a positive $2c_{\phi\Box}+c_{\phi D}$ and will therefore already deviate from a general statement on the sign of the linear combination by itself.} where $S_i$ and $S_j$ can be the same or different fields. The combination of a trilinear and a quartic coupling gives rise to a triangle diagram which, due to linear dependence on the quartic coupling, cannot, by itself, result in fixed sign. However, the presence of both types of couplings means that the box, Fig.~\ref{fig:box-all}, and bubble, Fig.~\ref{fig:scalartopologies}, contributions will also be present. Exploring the interplay between these contributions, one can obtain precise predictions on the sign, since the box-, triangle- and bubble-diagram contributions can in some cases be rearranged into a sum of squares. In particular this can be seen for a two-field extension, with the following Lagrangian:
\begin{equation}
\label{eq:lag2fiedlscalar}
    \mathcal{L}\supset \lambda_N^{i} T_N (H^\dagger H) (\Phi^\dagger_i \Phi_i) + (\kappa\, T_\kappa H^\dagger\Phi_1 \Phi_2 + \mathrm{h.c.})\,,
\end{equation}
with $i=1,\,2$. Note that for just two extra scalars, if the quartic were to be off-diagonal in heavy flavour, a triangle contribution would not arise as it would be impossible to arrange the heavy fields quantum numbers such that the appropriate trilinear would also exist. 

Because we are only considering a quartic coupling the heavy fields to $\phi^\dagger \phi$, the bubble and triangle diagrams do not have discontinuities in negative $s$, thus these diagrams only contribute to $\sigma^{+-}$ as they cannot contribute to the doubly-charged channel. Therefore, if the box diagram b) cannot be generated, as is the case for the 2-field extension with complex scalars of Eq.~\eqref{eq:lag2fiedlscalar}, the total result can only generate $\sigma^{+-}$ and $2 c_{\phi \Box}+c_{\phi D}\leq0$ for any such theory.

Instead, if a theory can also generate the crossed box-diagram b), as for theories that have $\Delta\phi=2$ at tree-level at $\mathcal{O}(y^2_{NP})$ as explored above, the sign of the linear combination is no longer fixed. The quartic term can introduce destructive interference in $\sigma^{+-}$, while $\sigma^{++}$ is unaffected by it. We verified with \texttt{SOLD}~\cite{Guedes:2023azv,Guedes:2024vuf} that for a theory with a complex and a real scalar field, the sign could not be fixed for arbitrary values of the couplings.  These arguments apply to arbitrary number of heavy fields.

\subsubsection*{Fermion extensions}

The generation of $c_{\phi\Box}$ and $c_{\phi D}$ through new fermionic degrees of freedom, will always arise through the box diagrams. These new heavy fields can couple linearly (Granada fermions) with an interaction of the form $y\, \overline{\Psi}\phi\psi$, with $\Psi$ representing a BSM heavy fermion and $\psi$ a SM fermion. The box diagrams generated by these extensions with mixed light-heavy propagators always result in $\sigma^{++}=0$, as they only generate diagram a). As such the sign of $(2c_{\phi\Box}+c_{\phi D})$ is fixed to be negative\footnote{The Majorana fermions $N$ and $\Sigma$ are exceptions to the argument as they can generate the crossed diagrams (and $\sigma^{++}$). They still result in negative contributions.}. We show the explicit matching results in Tab.~\ref{tab:fermionshiggscouplings} for Granada fermions, confirming these findings.

\begin{table}[!htbp]
\centering
\setlength{\tabcolsep}{6pt}
\setlength{\defaultaddspace}{5pt}
\begin{tabular}{@{} l c c @{}}
\toprule
Representation
  & $16\pi^2 M^2\,\bigl(2c_{\phi\Box}+c_{\phi D}\bigr)$
  & $16\pi^2 M^2\, c_{\phi D}$ \\
\midrule
$N \sim (1,1,0)$
  & $-\dfrac{16\,\lambda_N^4}{3}$
  & $-\dfrac{5\,\lambda_N^4}{2}$ \\
\addlinespace
$E \sim (1,1,-1)$
  & $-\dfrac{7\,\lambda_E^4}{6}$
  & $-\dfrac{\lambda_E^4}{2}$ \\
\addlinespace
$\Delta_1 \sim (1,2,-\tfrac{1}{2})$
  & $-\dfrac{7\,\lambda_{\Delta_1}^4}{6}$
  & $-\dfrac{\lambda_{\Delta_1}^4}{2}$ \\
\addlinespace
$\Delta_3 \sim (1,2,-\tfrac{3}{2})$
  & $-\dfrac{7\,\lambda_{\Delta_3}^4}{6}$
  & $-\dfrac{2\,\lambda_{\Delta_3}^4}{3}$ \\
\addlinespace
$\Sigma \sim (1,3,0)$
  & $-\dfrac{5\,\lambda_\Sigma^4}{8}$
  & $-\dfrac{9\,\lambda_\Sigma^4}{32}$ \\
\addlinespace
$\Sigma_1 \sim (1,3,-1)$
  & $-\dfrac{35\,\lambda_{\Sigma_1}^4}{96}$
  & $-\dfrac{19\,\lambda_{\Sigma_1}^4}{96}$ \\
\addlinespace
$U \sim (3,1,\tfrac{2}{3})$
  & $-\dfrac{7\,\lambda_U^4}{2}$
  & $-\dfrac{3\,\lambda_U^4}{2}$ \\
\addlinespace
$D \sim (3,1,-\tfrac{1}{3})$
  & $-\dfrac{7\,\lambda_D^4}{2}$
  & $-\dfrac{3\,\lambda_D^4}{2}$ \\
\addlinespace
$Q_1 \sim (3,2,\tfrac{1}{6})$
  & $-\dfrac{7\bigl(\lambda_{dQ_1}^4+\lambda_{uQ_1}^4\bigr)}{2}$
  & $-2\bigl(\lambda_{dQ_1}^2-\lambda_{uQ_1}^2\bigr)^2$ \\
\addlinespace
$Q_5 \sim (3,2,-\tfrac{5}{6})$
  & $-\dfrac{7\,\lambda_{Q_5}^4}{2}$
  & $-2\,\lambda_{Q_5}^4$ \\
\addlinespace
$Q_7 \sim (3,2,\tfrac{7}{6})$
  & $-\dfrac{7\,\lambda_{Q_7}^4}{2}$
  & $-2\,\lambda_{Q_7}^4$ \\
\addlinespace
$T_1 \sim (3,3,-\tfrac{1}{3})$
  & $-\dfrac{35\,\lambda_{T_1}^4}{32}$
  & $-\dfrac{19\,\lambda_{T_1}^4}{32}$ \\
\addlinespace
$T_2 \sim (3,3,\tfrac{2}{3})$
  & $-\dfrac{35\,\lambda_{T_2}^4}{32}$
  & $-\dfrac{19\,\lambda_{T_2}^4}{32}$ \\\\
  \bottomrule
\end{tabular}
 \caption{One-loop matching contributions to $2c_{\phi\Box}+c_{\phi D}$ and $c_{\phi D}$ for heavy fermions interacting linearly with the SM. All entries are rescaled by $1/(16\pi^2 M^2)$, with $M$ the mass of the heavy field.
We write $\lambda_X^2 \equiv \lambda_X^i\bar\lambda_X^i$, with summation over $i$
understood, and $\lambda_X^4 \equiv \lambda_X^i\bar\lambda_X^i \lambda_X^j\bar\lambda_X^j$.}
\label{tab:fermionshiggscouplings}
\end{table}

For models with two heavy fermions (real or complex) coupling non-linearly to the SM, both $\sigma_{+-}$ and $\sigma_{++}$ can in general be generated. To explore whether a condition on the sign can still be determined let us start with a 2-fermion extension described by:
\begin{equation}
    \mathcal{L}\supset T \phi \overline{\Psi}_1 (y_{V}+y_{A} \gamma_5) \Psi_2 + \mathrm{h.c.}\,,
\end{equation}

where $\Psi_{(1,2)}$ are the heavy fermions and $T$ is the Clebsch-Gordan contracting the Higgs with the fermions (with suppressed gauge indices for simplicity). The resulting discontinuities associated with the diagrams of Fig.~\ref{fig:box-all} read

\begin{subequations}
\begin{align}
    A^{ij}=& \bigg\{\frac{4 |y_V|^4}{5 M^2} + \frac{2|y_A|^2 |y_V|^2}{ M^2} 
    +\frac{2|y_A|^4}{3 M^2}\bigg\} T_{i m l} T^*_{i m k} T^*_{j n l} T_{j n k} + (i\leftrightarrow j)\,, \qquad A^{i\bar{j}}=0\\
    B^{ij}=& 0\,,
    B^{i\bar{j}}= \bigg\{ \frac{2|y_A|^4}{3 M^2} +\frac{4|y_V|^4}{5M^2} +\frac{4|y_A|^2|y_V|^2}{3M^2} - \frac{2\mathrm{Re}[(y_V y_A^*)^2]}{3M^2}\bigg\}T_{i m l} T^*_{i m k} T_{j n l} T^*_{j n k}\,,\label{eq:fermionsb2}\\
    C^{ij}=& \bigg\{ -\frac{ |y_V|^4}{45M^2}-\frac{ |y_A|^4}{3M^2}\bigg\}T_{i m l}T^*_{i n k}T_{jnl}T^*_{jmk}\,,\label{eq:fermionsc1}\\
    C^{i\bar{j}}=& \bigg\{\frac{2\mathrm{Re}[(y_A y_V^*)^2]}{3 M^2} -\frac{|y_V|^4}{45 M^2}-\frac{|y_A|^4}{3 M^2} +\frac{2|y_V|^2|y_A|^2}{3 M^2}\bigg\}T_{i m l}T^*_{i n k}T_{jnl}T^*_{jmk}\label{eq:fermionsc2}\,.
\end{align}
\end{subequations}
The discontinuities associated with diagrams (b) and (c), \cref{eq:fermionsb2,eq:fermionsc1,eq:fermionsc2}, are only generated if one of the fermions is real, otherwise the diagrams do not exist. Therefore, since $A^{i\overline{j}}=0$, an extension with 2 complex fermions will always result in a negative $2c_{\phi\Box}+c_{\phi D}$ and $c_{\phi D}$. When one of the fermions is real, one has to look at the sum of all contributions. 
For $i=j$, the contributions from diagrams (b) and (c) only result in a term proportional to $|y_A|^2|y_V|^2$, smaller than the corresponding term from $A^{ij}$. 
Therefore, considering also Eq.~\eqref{eq:condition}, a complex and a real fermion extension results in a negative $2c_{\phi\Box}+c_{\phi D}$. We cannot, however, state anything about the sign of $c_{\phi D}$ in full generality.

To generalise to multi-fermion extensions we will move to a general theory of fermions. As was the case with scalars, only
theories mediating $\Delta\phi=2$ at $y^2$ order
(real fermions or extensions with at least 3 fields and a particular set of couplings) 
can generate diagrams (b) and (c) of Fig.~\ref{fig:box-all}. For the general theory we will consider only the interaction between left-handed fermions described by\footnote{See Ref.~\cite{Fonseca:2025cls} for the construction of a general fermionic EFT.}
\begin{equation}
    \mathcal{L}\supset y^{iab}_1 \bar{\Psi}_a\Psi^C_b \phi_i + y^{iab}_2 \bar{\Psi}_a\Psi^C_b \phi^\dagger_i + \mathrm{h.c.}\,.
\end{equation}

This theory results in
\begin{align}
A^{ij} &= \frac{4}{15M^2}\,\mathrm{Tr}\Big[13\,y_1 y_1^\dagger y_1 y_1^\dagger + y_1 y_1^\dagger y_1 y_2 + y_1 y_1^\dagger y_2^\dagger y_1^\dagger + 22\,y_1 y_1^\dagger y_2^\dagger y_2 \nonumber\\
&\qquad - 2\,y_1 y_2 y_1 y_2 + y_1 y_2 y_2^\dagger y_2 - 2\,y_1^\dagger y_2^\dagger y_1^\dagger y_2^\dagger + y_1^\dagger y_2^\dagger y_2 y_2^\dagger \nonumber\\
&\qquad + 13\,y_2 y_2^\dagger y_2 y_2^\dagger\Big] \nonumber\\
A^{i\bar{j}}&=0
\\[4pt]
B^{ij}&=0, \nonumber\\
B^{i\bar{j}} &= \frac{4}{15M^2}\,\mathrm{Tr}\Big[8\,y_1 y_1 y_1^\dagger y_1^\dagger + y_1 y_1 y_1^\dagger y_2 - 2\,y_1 y_1 y_2 y_2 + y_1 y_1^\dagger y_1^\dagger y_2^\dagger \nonumber\\
&\qquad + 26\,y_1 y_1^\dagger y_2 y_2^\dagger + 6\,y_1 y_2 y_1^\dagger y_2^\dagger + y_1 y_2 y_2 y_2^\dagger - 2\,y_1^\dagger y_1^\dagger y_2^\dagger y_2^\dagger \nonumber\\
&\qquad + y_1^\dagger y_2 y_2^\dagger y_2^\dagger + 8\,y_2 y_2 y_2^\dagger y_2^\dagger\Big] 
\\[4pt]
C^{ij} &= \frac{4}{45M^2}\,\mathrm{Tr}\Big[-4\,y_1 y_1 y_1^\dagger y_1^\dagger + 7\,y_1 y_1 y_1^\dagger y_2 - 4\,y_1 y_1 y_2 y_2 + 7\,y_1 y_1^\dagger y_1^\dagger y_2^\dagger \nonumber\\
&\qquad - 38\,y_1 y_1^\dagger y_2 y_2^\dagger + 22\,y_1 y_2 y_1^\dagger y_2^\dagger + 7\,y_1 y_2 y_2 y_2^\dagger - 4\,y_1^\dagger y_1^\dagger y_2^\dagger y_2^\dagger \nonumber\\
&\qquad + 7\,y_1^\dagger y_2 y_2^\dagger y_2^\dagger - 4\,y_2 y_2 y_2^\dagger y_2^\dagger\Big] \nonumber
\\[4pt]
C^{i\bar{j}} &= \frac{4}{45M^2}\,\mathrm{Tr}\Big[11\,y_1 y_1 y_1^\dagger y_1^\dagger + 7\,y_1 y_1 y_1^\dagger y_2 - 4\,y_1 y_1 y_2 y_2 + 7\,y_1 y_1^\dagger y_1^\dagger y_2^\dagger \nonumber\\
&\qquad - 38\,y_1 y_1^\dagger y_2 y_2^\dagger - 8\,y_1 y_2 y_1^\dagger y_2^\dagger + 7\,y_1 y_2 y_2 y_2^\dagger - 4\,y_1^\dagger y_1^\dagger y_2^\dagger y_2^\dagger \nonumber\\
&\qquad + 7\,y_1^\dagger y_2 y_2^\dagger y_2^\dagger + 11\,y_2 y_2 y_2^\dagger y_2^\dagger\Big]\,,
\end{align}
where we have omitted gauge indices for simplicity.
The full result does not have a fix sign, so that nothing can be said about $2c_{\phi\Box} + c_{\phi D}$ or $c_{\phi D}$ in full generality, when the field content includes 3 or more fermions. However, some information can be obtained by expressing the result in terms of scalar and pseudo-scalar coupling matrices, $S\equiv (y_1+y_2^\dagger)/2$ and $P\equiv(y_1-y_2^\dagger)/2$, with the sum of contributions reading
\begin{equation}
A^{ii}-B^{i\overline{i}}+C^{ii}-C^{i\overline{i}}=\frac{4}{45M^2}\operatorname{Tr}\Big[
72[S,S^\dagger]^2+60[P,P^\dagger]^2
+180[S,S^\dagger][P,P^\dagger]
\Big]\,.
\end{equation}
In this way it becomes clear that both scalar and pseudo-scalar couplings must exist for the WC to be positive.

\subsubsection*{Vector extensions}

Vectors, $V_\mu$, in the Granada dictionary can generate tree-level effects in Higgs couplings through couplings such as $\phi \partial_\mu \phi V^\mu$ or $\phi^\dagger \partial_\mu \phi V^\mu$ .
For a real $V_\mu$, the $\phi \phi^\dagger \rightarrow \phi \phi^\dagger$ scattering proceeds through an s-channel exchange (with a discontinuity in $s>0$) and a t-channel diagram whose $t\to0$ limit yields a finite $c_\infty$. For $i=j$, it was shown in Refs.~\cite{Low:2009di,Falkowski:2012vh} that $c_{\infty}$ has a positive definite contribution, resulting in $2c_{\phi\Box} + c_{\phi D}\leq0$.  For $i\neq j$ a sign cannot be attributed to $c_{\infty}$ and therefore nothing can be said about $c_{\phi D}$.

For a complex vector, the s-channel exchange in $\phi \phi^\dagger \rightarrow \phi \phi^\dagger$ results in a discontinuity in $s<0$. The corresponding coupling $\phi\partial_\mu \phi V^\mu$ can be split in its symmetric and antisymmetric parts, which would correspond to $V$ representing the $\mathcal{W}_1\sim(1,3,1)$ and $\mathcal{B}_1\sim(1,1,1)$ heavy vectors, respectively. The sign of the discontinuity is fixed.  For $\mathcal{B}_1$ this results in $\sigma^{+-}= 0$ and $\sigma^{+0}\geq 0$. However, $\mathcal{B}_1$ does not contain a charge-2 state, so $\sigma^{++}=0$ as well, and therefore $2 c_{\phi\Box} + c_{\phi D} = 0$, while $c_{\phi D} > 0$. For $\mathcal{W}_1$, the resulting discontinuity\footnote{The fact that $\mathcal{W}_1$ results in an unphysical negative discontinuity reinforces the result of Ref.~\cite{Fonseca:2022wtz}, where an antisymmetric coupling is necessary to ensure the consistent factorization of the 4-point amplitude.} implies that $2 c_{\phi\Box} + c_{\phi D} \leq0$ and $c_{\phi D}\leq0$.

At one-loop the situation complicates significantly. On one hand, a heavy vector by itself is not in general a renormalizable theory, needing to be extended with the appropriate ghosts, Goldstones and radial modes~\cite{Grojean:2024tcw,Thomsen:2024abg}.  On the other hand, considering the propagation of heavy vector degrees of freedom often results in a divergent $c_{\infty}$. For now we will neglect the former issue with heavy vectors and perform computations in Feynman gauge. Our approach is to connect the existence of certain couplings in the UV theory with the signs that specific effective interactions (even if they do not represent all the contributions in a complete UV scenario) obtain in the IR. As such, this section should be taken as an exploration on the consequences of certain coupling structures, as made clear by the final results in Table~\ref{tab:summaryHiggs}, and not by complete theories of heavy vectors. We will comment at the end of the section on the role of a more complete theory in the final results. The second problem, the divergence of the boundary term, is more critical since in principle it may invalidate the use of the dispersion relations, Eq.~\eqref{eq:WWdispersion}. 

To circumvent this latter divergent $c_{\infty}$ issue, we will not take the contour of the amplitude to infinity. One usually does so in derivations relating to positivity since general statements can be made at $s\rightarrow\infty$ appealing to the Froissart-Martin bound~\cite{PhysRev.123.1053,PhysRev.129.1432,PhysRev.135.B1375}. But as long as the contour does not pass through new non-analiticities, choosing a different radius for the contour cannot affect the results. Indeed, the leading-order contribution to the contour integral, Eq.~\eqref{eq:contour}, from the arcs can be written as 
\begin{equation}
    c^n_\Lambda = \frac{1}{2 \pi} \int_0^{2\pi} d\theta \frac{\mathcal{A}^{ab}(\Lambda e^{i\theta})}{(\Lambda e^{i\theta}-\mu^2)^{n+1}}(\Lambda e^{i\theta})\,.
\end{equation}
We have explicitly verified the independence of the dispersion relation with regards to the radius of the contour. In particular, we have verified by regulating the integrals in Eq.~\eqref{eq:ndispersion}, that the divergences in $c_{\infty}$ resulting from an angular integral cancel exactly with those arising from the $s$-integral over the discontinuities of the UV amplitudes.  
This approach simply splits a typical matching computation into the form of the dispersion relations, Eq.~\eqref{eq:ndispersion}, in a similar fashion to the method explored in Ref.~\cite{DeAngelis:2023bmd}. As a final cross-check, we find agreement when comparing the matching conditions obtained by fixing the contour with the matching condition obtained with \texttt{Matchmakereft}~\cite{Carmona:2021xtq}.

\subsection*{Vectors at one loop}

As with scalars, a coupling of the form $|\phi|^2 |V|^2$ is always allowed, whereas $\phi^2 V^2 + \mathrm{h.c.}$ only arises in some scenarios. The results are the same as for scalars: $|\phi|^2 |V|^2$ generates a topology with an $s>0$ discontinuity and $\phi^2 V^2+ \mathrm{h.c.}$ does it for $s<0$. The former contributes to negative $2 c_{\phi\Box} + c_{\phi D} $ and $c_{\phi D}$ and the latter to positive values.

Considering now the trilinear coupling $\phi V_{\mu}V'^\mu$ the proof of the sign of its contributions follows the scalar case, see Eq.~\eqref{eq:resultsdiagbox}. As such the same conclusions hold, as a box diagram of heavy vectors contributes with a negative sign to $2c_{\phi\Box}+c_{\phi D}$. Likewise, adding to this discussion the unavoidable quartic coupling $|\phi|^2 |V|^2$ results in the same conclusions as in the scalar case. If the UV does not generate the crossed diagrams b) and c) of Fig.~\ref{fig:box-all}, then $2c_{\phi\Box}+c_{\phi D}\leq0$.  When these diagrams do exist, nothing can be said in generality. As before, these diagrams arise when the UV can generate a $\Delta\phi =2$ process at order $y^2$.

The equivalence of the arguments between the scalar extensions and the vector extensions follows from the fact that the couplings considered have the same Feynman rules as the scalar case up to a metric factor which, upon contraction, gives an overall factor of 4, thus resulting in the same discontinuities as in Eq.~\eqref{eq:resultsdiagbox} multiplied by 4, as can be seen from Eqs.~\eqref{eq:resultsboxvbosons}.

\subsection*{Vectors and scalars}
Finally, consider theories which include vectors and scalars. The possible diagrams and their discontinuities are lengthy and we therefore leave them for App.~\ref{app:vectors}. Here we comment on the few cases where definite conclusions can be obtained on the signs of Higgs couplings. 

Considering a theory with the trilinear coupling $\phi^\dagger \stackrel{\leftrightarrow}{\partial}_\mu \Phi V^\mu + \mathrm{h.c.}$, we can see from the generated discontinuities, Eqs.~\eqref{eqs:discbox-vector-scalar}, associated with the box diagrams of Fig.~\ref{fig:box-gauge-scalar}, that when only the first two diagrams, (a) and (b) are generated,\footnote{The equivalent of diagram (a) of Fig.~\ref{fig:box-all} mentioned in the previous sections, but now two versions exist depending on the positions of the heavy vectors and scalars.} $2c_{\phi\Box}+c_{\phi D}$ and $c_{\phi D}$ are negative. As before, this is the case for 2-field extensions with a complex vector and a complex scalar. In the presence of real fields or 3-field extensions with a particular set of couplings, the crossed diagrams can be generated and nothing can be said in full generality about the sign of the resulting coefficients.

One can also consider more general cases involving more couplings. Little can be said in full generality for these cases and as such we leave the results and discussion for App.~\ref{app:vectors}.

Finally, let us comment on the applicability of these results involving heavy vectors. As mentioned above, they should be taken as statements for a particular coupling, in this case involving only the heavy vector. However, a consistent renormalizable theory with a massive vector needs to include the appropriate ghosts, Goldstones and radial modes with couplings that are related among themselves. The results discussed in this section were computed in Feynman gauge ($\xi=1$), so one would need to include the effects of the remaining degrees of freedom with the appropriate couplings to obtain the correct, gauge-independent result.  See Ref.~\cite{Thomsen:2024abg} for ongoing discussions on the treatment of matching of heavy vectors and the sensitivity to UV details.
However, in light of our results one can attempt to reconstruct the sign of a more complete theory. When there is a fixed sign for the coupling structures with heavy vectors, for example when the vector does not break $\Delta\phi=2$ at tree-level, the sign of the corresponding Goldstone couplings is also fixed, as it is covered by the scalar and scalar-vector cases explored. A ghost contribution still needs to be considered; it can be recast from the scalar results, taking into account the negative sign from the ghost fermionic statistics. Given that a possible trilinear ghost-Higgs coupling, $\kappa_{c\bar{c}\phi}$ can be related to the vector-Higgs coupling, $\kappa_{VV\phi}$ by gauge invariance, $\kappa_{c\bar{c}\phi}=-1/2\kappa_{VV\phi}$ in Feynman gauge, one can inspect what happens to the sum of the contributions. From the results of App.~\ref{app:intro} we have observed that the contributions still result in a negative WC~\cite{McCullough:2023szd}. The introduction of other degrees of freedom – like real radial modes – could change this conclusion depending on the coupling structure. It would be interesting to understand how the complete UV theory in general would affect the sign statements of WCs.

\subsection{General masses}
The results for this section have so far assumed that the heavy fields have the same mass. This simplification makes it so that the mass-dependent loop functions of every diagram are $\propto1/M^2$. For arbitrary mass configurations this will no longer be the case.

The different kinematical factors will not be relevant when the UV contributes only to $\sigma^{+-}$.  This was the case for the $H H^\dagger S S^\dagger$ quartic interaction which does not produce the doubly-charged state, or when a trilinear coupling only generates diagram a) (of Fig.~\ref{fig:box-all}). In these instances, the UV contributes only to $\sigma^{+-}$ and therefore $2c_{\phi\Box}+c_{\phi D}\leq0$ for any mass configuration of the internal particles. 

However, when the theory generates $\sigma^{++}$, which in the explored theories is only the case when the box-diagram b) or c) of Fig.~\ref{fig:box-all} are generated, the arguments presented relied on $\sigma^{+-}\geq\sigma^{++}$, and were only valid for the mass degenerate case. That is because diagrams contributing to both cross-sections can have different weights, coming from different kinematic factors, when the internal heavy fields have non-degenerate masses. Let us stress again that for the crossed box-diagrams b) or c) to be generated, the UV must contain a real field (fermion, scalar or vector) or a combination of couplings such that the same particle couples to both $H$ and $H^\dagger$ in such a way that a $\Delta\phi=2$ process can be induced at order $y^2$.  For heavy scalars this means the combination of couplings $S_1 S_2 \phi + S_1^\dagger S_3 \phi$ must be present.

\usetikzlibrary{arrows.meta, decorations.markings, decorations.pathmorphing}

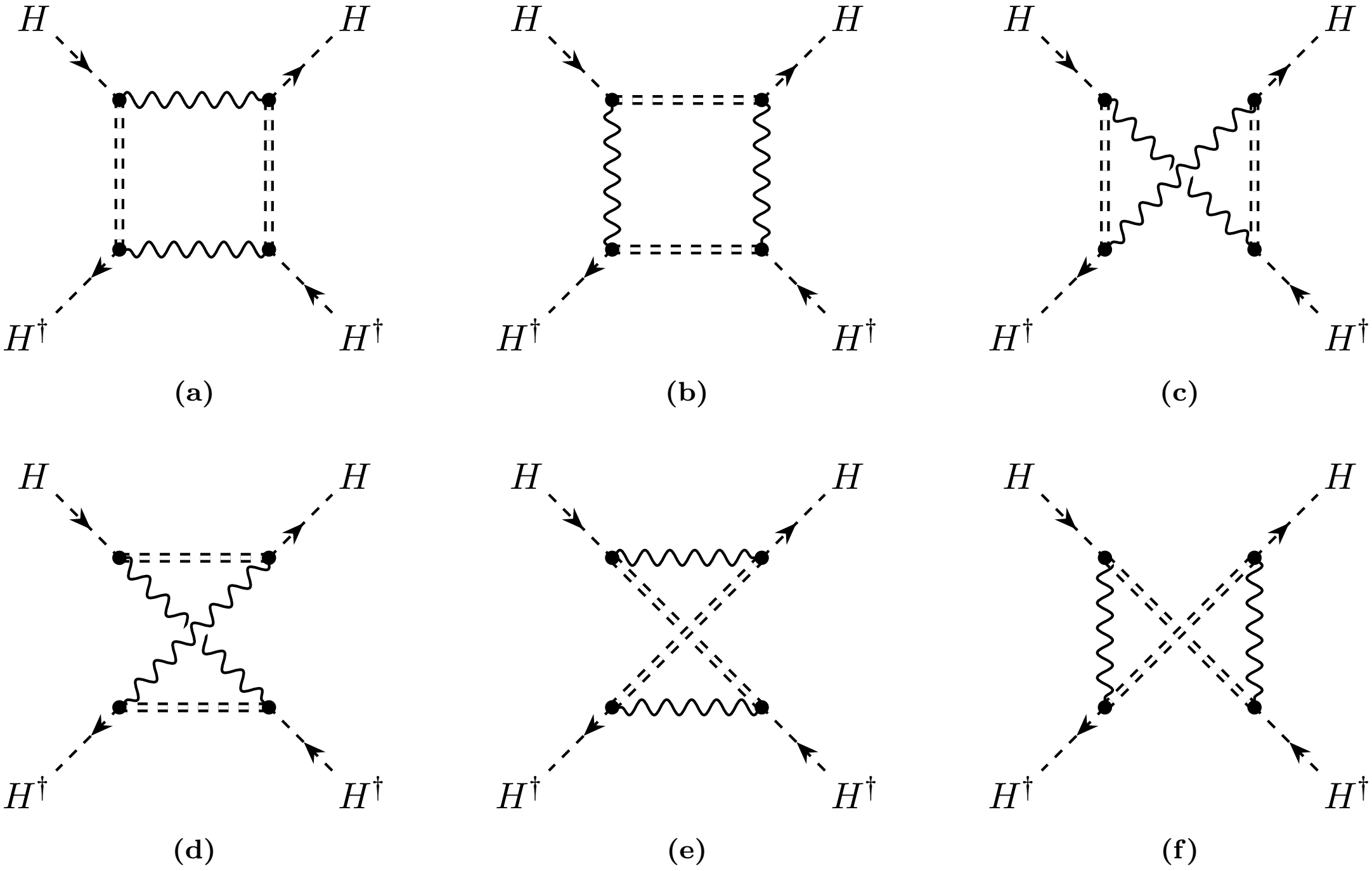
\begin{figure}[t]
\centering
\tikzset{
  hsvvtx/.style={circle, fill=black, inner sep=1.5pt},
  hsvleg/.style={dashed, thick, postaction={decorate},
    decoration={markings, mark=at position #1 with {\arrow{Stealth}}}}, 
  hsvside/.style={thick, decorate,
    decoration={snake, amplitude=0.8mm, segment length=2.6mm, pre length=0mm, post length=0mm}},
  hsvdiag/.style={thick, decorate,
    decoration={snake, amplitude=0.8mm, segment length=2.76mm, pre length=0mm, post length=0mm}},
  hsvscalar/.style={dashed, double, thick, double distance=1.3pt},
}

\begin{subfigure}[b]{0.32\textwidth}
\centering
\begin{tikzpicture}[scale=0.6]
  \coordinate (A) at (-1.3, 1.3); 
  \coordinate (B) at ( 1.3, 1.3); 
  \coordinate (C) at ( 1.3,-1.3); 
  \coordinate (D) at (-1.3,-1.3); 
  \draw[hsvside] (A) -- (B);
  \draw[hsvscalar] (B) -- (C);
  \draw[hsvside] (C) -- (D);
  \draw[hsvscalar] (D) -- (A);
  \draw[hsvleg=0.55] (-2.4, 2.4) -- (A);
  \draw[hsvleg=0.45] (D) -- (-2.4,-2.4);
  \draw[hsvleg=0.55] (B) -- ( 2.4, 2.4);
  \draw[hsvleg=0.45] ( 2.4,-2.4) -- (C);
  \foreach \p in {A,B,C,D} \node[hsvvtx] at (\p) {};
  \node[anchor=south east, inner sep=1.5pt] at (-2.4, 2.4) {$H$};
  \node[anchor=north east, inner sep=1.5pt] at (-2.4,-2.4) {$H^{\dagger}$};
  \node[anchor=south west, inner sep=1.5pt] at ( 2.4, 2.4) {$H$};
  \node[anchor=north west, inner sep=1.5pt] at ( 2.4,-2.4) {$H^{\dagger}$};
\end{tikzpicture}
\caption{}
\end{subfigure}
\hfill
\begin{subfigure}[b]{0.32\textwidth}
\centering
\begin{tikzpicture}[scale=0.6]
  \coordinate (A) at (-1.3, 1.3); 
  \coordinate (B) at ( 1.3, 1.3); 
  \coordinate (C) at ( 1.3,-1.3); 
  \coordinate (D) at (-1.3,-1.3); 
  \draw[hsvscalar] (A) -- (B);
  \draw[hsvside] (B) -- (C);
  \draw[hsvscalar] (C) -- (D);
  \draw[hsvside] (D) -- (A);
  \draw[hsvleg=0.55] (-2.4, 2.4) -- (A);
  \draw[hsvleg=0.45] (D) -- (-2.4,-2.4);
  \draw[hsvleg=0.55] (B) -- ( 2.4, 2.4);
  \draw[hsvleg=0.45] ( 2.4,-2.4) -- (C);
  \foreach \p in {A,B,C,D} \node[hsvvtx] at (\p) {};
  \node[anchor=south east, inner sep=1.5pt] at (-2.4, 2.4) {$H$};
  \node[anchor=north east, inner sep=1.5pt] at (-2.4,-2.4) {$H^{\dagger}$};
  \node[anchor=south west, inner sep=1.5pt] at ( 2.4, 2.4) {$H$};
  \node[anchor=north west, inner sep=1.5pt] at ( 2.4,-2.4) {$H^{\dagger}$};
\end{tikzpicture}
\caption{}
\end{subfigure}
\hfill
\begin{subfigure}[b]{0.32\textwidth}
\centering
\begin{tikzpicture}[scale=0.6]
  \coordinate (A) at (-1.3, 1.3); 
  \coordinate (B) at ( 1.3, 1.3); 
  \coordinate (C) at ( 1.3,-1.3); 
  \coordinate (D) at (-1.3,-1.3); 
  \draw[hsvscalar] (A) -- (D);
  \draw[hsvscalar] (B) -- (C);
  \draw[hsvdiag] (A) -- (C);
  \draw[white, line width=6pt] (0.26,0.26) -- (-0.26,-0.26); 
  \draw[hsvdiag] (B) -- (D);
  \draw[hsvleg=0.55] (-2.4, 2.4) -- (A);
  \draw[hsvleg=0.45] (D) -- (-2.4,-2.4);
  \draw[hsvleg=0.55] (B) -- ( 2.4, 2.4);
  \draw[hsvleg=0.45] ( 2.4,-2.4) -- (C);
  \foreach \p in {A,B,C,D} \node[hsvvtx] at (\p) {};
  \node[anchor=south east, inner sep=1.5pt] at (-2.4, 2.4) {$H$};
  \node[anchor=north east, inner sep=1.5pt] at (-2.4,-2.4) {$H^{\dagger}$};
  \node[anchor=south west, inner sep=1.5pt] at ( 2.4, 2.4) {$H$};
  \node[anchor=north west, inner sep=1.5pt] at ( 2.4,-2.4) {$H^{\dagger}$};
\end{tikzpicture}
\caption{}
\end{subfigure}

\vspace{1.2em}

\begin{subfigure}[b]{0.32\textwidth}
\centering
\begin{tikzpicture}[scale=0.6]
  \coordinate (A) at (-1.3, 1.3); 
  \coordinate (B) at ( 1.3, 1.3); 
  \coordinate (C) at ( 1.3,-1.3); 
  \coordinate (D) at (-1.3,-1.3); 
  \draw[hsvscalar] (A) -- (B);
  \draw[hsvscalar] (C) -- (D);
  \draw[hsvdiag] (A) -- (C);
  \draw[white, line width=6pt] (0.26,0.26) -- (-0.26,-0.26); 
  \draw[hsvdiag] (B) -- (D);
  \draw[hsvleg=0.55] (-2.4, 2.4) -- (A);
  \draw[hsvleg=0.45] (D) -- (-2.4,-2.4);
  \draw[hsvleg=0.55] (B) -- ( 2.4, 2.4);
  \draw[hsvleg=0.45] ( 2.4,-2.4) -- (C);
  \foreach \p in {A,B,C,D} \node[hsvvtx] at (\p) {};
  \node[anchor=south east, inner sep=1.5pt] at (-2.4, 2.4) {$H$};
  \node[anchor=north east, inner sep=1.5pt] at (-2.4,-2.4) {$H^{\dagger}$};
  \node[anchor=south west, inner sep=1.5pt] at ( 2.4, 2.4) {$H$};
  \node[anchor=north west, inner sep=1.5pt] at ( 2.4,-2.4) {$H^{\dagger}$};
\end{tikzpicture}
\caption{}
\end{subfigure}
\hfill
\begin{subfigure}[b]{0.32\textwidth}
\centering
\begin{tikzpicture}[scale=0.6]
  \coordinate (A) at (-1.3, 1.3); 
  \coordinate (B) at ( 1.3, 1.3); 
  \coordinate (C) at ( 1.3,-1.3); 
  \coordinate (D) at (-1.3,-1.3); 
  \draw[hsvside] (A) -- (B);
  \draw[hsvside] (C) -- (D);
  \draw[hsvscalar] (A) -- (C);
  \draw[white, line width=6pt] (0.26,0.26) -- (-0.26,-0.26); 
  \draw[hsvscalar] (B) -- (D);
  \draw[hsvleg=0.55] (-2.4, 2.4) -- (A);
  \draw[hsvleg=0.45] (D) -- (-2.4,-2.4);
  \draw[hsvleg=0.55] (B) -- ( 2.4, 2.4);
  \draw[hsvleg=0.45] ( 2.4,-2.4) -- (C);
  \foreach \p in {A,B,C,D} \node[hsvvtx] at (\p) {};
  \node[anchor=south east, inner sep=1.5pt] at (-2.4, 2.4) {$H$};
  \node[anchor=north east, inner sep=1.5pt] at (-2.4,-2.4) {$H^{\dagger}$};
  \node[anchor=south west, inner sep=1.5pt] at ( 2.4, 2.4) {$H$};
  \node[anchor=north west, inner sep=1.5pt] at ( 2.4,-2.4) {$H^{\dagger}$};
\end{tikzpicture}
\caption{}
\end{subfigure}
\hfill
\begin{subfigure}[b]{0.32\textwidth}
\centering
\begin{tikzpicture}[scale=0.6]
  \coordinate (A) at (-1.3, 1.3); 
  \coordinate (B) at ( 1.3, 1.3); 
  \coordinate (C) at ( 1.3,-1.3); 
  \coordinate (D) at (-1.3,-1.3); 
  \draw[hsvside] (A) -- (D);
  \draw[hsvside] (B) -- (C);
  \draw[hsvscalar] (A) -- (C);
  \draw[white, line width=6pt] (0.26,0.26) -- (-0.26,-0.26); 
  \draw[hsvscalar] (B) -- (D);
  \draw[hsvleg=0.55] (-2.4, 2.4) -- (A);
  \draw[hsvleg=0.45] (D) -- (-2.4,-2.4);
  \draw[hsvleg=0.55] (B) -- ( 2.4, 2.4);
  \draw[hsvleg=0.45] ( 2.4,-2.4) -- (C);
  \foreach \p in {A,B,C,D} \node[hsvvtx] at (\p) {};
  \node[anchor=south east, inner sep=1.5pt] at (-2.4, 2.4) {$H$};
  \node[anchor=north east, inner sep=1.5pt] at (-2.4,-2.4) {$H^{\dagger}$};
  \node[anchor=south west, inner sep=1.5pt] at ( 2.4, 2.4) {$H$};
  \node[anchor=north west, inner sep=1.5pt] at ( 2.4,-2.4) {$H^{\dagger}$};
\end{tikzpicture}
\caption{}
\end{subfigure}

\caption{One-loop diagrams with box-topology with internal heavy scalars and heavy vectors.}
\label{fig:box-gauge-scalar}
\end{figure}

\subsection{The Zodiac chart of Higgs couplings}

Arranging all the results and arguments presented in this section results in Table~\ref{tab:summaryHiggs} where the signs of $2 c_{\phi\Box}+c_{\phi D}$ and $c_{\phi D}$ are associated with the couplings that can generate them. The symbols $+$ or $-$ denote positive or negative contributions respectively; when they appear without any $^*$ it means the statement applies to any $n$-field extension containing that coupling.  When restrictions on the UV theory (for instance mass degeneracy) are necessary to obtain a definite statement, these are added in the \emph{Notes} column. Theories are divided among those which do not generate the crossed diagrams b) and c) of Fig.~\ref{fig:box-all} and those that can. As explored in detail before, for a theory to be able to generate the crossed diagrams it must be able to break Higgs number by two units $\Delta\phi=2$, thus allowing $\phi\phi\rightarrow X$, with $X$ a multi-particle state.  This occurs at tree-level proportional to $y^2_{NP}$, so that it results in a one-loop effect. Examples of such theories are those that have a real field, or a 3-field extension with couplings $S_1 S_2 \phi + S_1^\dagger S_3 \phi$. In the table we refer to these theories as $\Hb,\,\mathrm{at}\, \mathcal{O}(y^2_{NP})$. The existence of the crossed diagrams is a necessary condition for $\sigma^{++}$ to be non-zero and for $2 c_{\phi\Box}+c_{\phi D}$ to be positive. Note that in the same vein, crossed diagrams are necessary for $\sigma^{+0}\neq0$ and therefore, when they are absent, $c_{\phi D}\leq0$. Whenever an argument on the relative magnitude of the cross-sections was used, it held only for $i=j$ and therefore nothing can be said for $c_{\phi D}$.

From inspection of the table, most UVs populate the negative branch for $2 c_{\phi\Box}+c_{\phi D}$. A measurement of a positive sign for this linear combination would then point to the more specific types of UVs that one can read from the table.

Another alternative not covered by our arguments is that the UV is strongly-coupled. Under an extra assumption, that the high-energy behaviour of the theory is universal between all irreducible representations of the two-particle state being scattered, $c_\infty$ has been shown to vanish for strongly-coupled theories~\cite{Bellazzini:2014waa}. In this case, again it is a question of which cross-section, $\sigma^{+-}$ or $\sigma^{++}$ dominates. Indeed, for composite Higgs scenarios one would generically expect the UV to contain doubly-charged resonances, implying $\sigma^{++}\neq0$.  Nonetheless, in~\cite{Low:2009di,Falkowski:2012vh} composite Higgs scenarios with compact cosets were identified with negative signs for $2c_{\phi\Box}+c_{\phi D}$.

\begin{table}[t]
\centering
\caption{Summary of the signs of 4-Higgs coefficients generated by different combinations of UV couplings. The column $\Hb$ identifies theories where the UV breaks Higgs number by two units at second order in the new physics couplings ($\phi\phi\to X$ with $X$ a two-particle heavy state), a necessary condition for $\sigma^{++}\neq 0$ at one loop. The symbols $-$ ($+$) corresponds to coupling structures which result in a negative (positive) WC; if accompanied by a $^*$, there are some conditions that must be met for the negativity statement, which are present in the Notes column. The symbol $\times$ corresponds to cases where no general statement can be derived. Statements about vectors should be understood regarding only the specific coupling and not a complete UV theory.}
\label{tab:summaryHiggs}
\vspace{0.5em}
\renewcommand{\arraystretch}{1.25}
\makebox[\textwidth][c]{
\small
\begin{tabular}{l l c c c l}
\toprule
Fields & Couplings & $\Hb$ & $2c_{\phi\Box}+c_{\phi D}$ & $c_{\phi D}$ & Notes \\
\midrule
\multirow{6}{*}{Scalars, $\Phi$}
 & $(\phi^\dagger\phi)\,\Phi^\dagger\Phi$ &        & $-$      & $-$      & \\
\cmidrule(l){2-6}
 & $(\phi\phi)\,\Phi\Phi$                 & \cmark & $+$      & $+$      & \\
\cmidrule(l){2-6}
 & \multirow{2}{*}{$\phi\,\Phi_i\Phi_j$}  &        & $-$      & $-$ & Arbitrary masses \\
 &                                        & \cmark & $-^*$    & $\times$ & $^*$Only degenerate, else $\times$\\
\cmidrule(l){2-6}
 & \multirow{2}{*}{$\phi\,\Phi_i\Phi_j+(\phi^\dagger\phi)\,\Phi_i^\dagger\Phi_j$} &        & $-$      & $-$ & Arbitrary masses \\
 &                                        & \cmark & $\times$ & $\times$ & \\
\midrule
\multirow{2}{*}{Fermions, $\Psi$}
 & \multirow{2}{*}{$\phi\,\overline{\Psi}\Psi$} &        & $-$      & $-$ & Arbitrary masses \\
 &                                        & \cmark & $-^*$    & $\times$ & $^*$Degenerate $\leq2$ fields, else $\times$ \\
\midrule
\multirow{6}{*}{Vectors, $V_\mu$}
 & $(\phi^\dagger\phi)\,V^\dagger_\mu V^\mu$ &        & $-$   & $-$ & \\
\cmidrule(l){2-6}
 & $(\phi\phi)\,V_\mu V^\mu$                 & \cmark & $+$   & $+$      & \\
\cmidrule(l){2-6}
 & \multirow{2}{*}{$\phi\,V_{\mu,i}V^\mu_j$} &        & $-$   & $-$ & Arbitrary masses \\
 &                                           & \cmark & $-^*$ & $\times$ & $^*$Only degenerate, else $\times$ \\
\cmidrule(l){2-6}
 & \multirow{2}{*}{$\phi\,V_{\mu,i}V^\mu_j+(\phi^\dagger\phi)\,V_{\mu,i}^\dagger V^\mu_j$} &        & $-$      & $-$ & Arbitrary masses \\
 &                                           & \cmark & $\times$ & $\times$ & \\
\midrule
\multirow{5}{*}{\shortstack[l]{Vectors \&\\ scalars}}
 & \multirow{2}{*}{$\phi\,\partial_\mu\Phi\,V^\mu$} &        & $-$      & $-$      & \\
 &                                        & \cmark & $\times$ & $\times$ & \\
\cmidrule(l){2-6}
 & \multirow{2}{*}{$\phi\,\partial_\mu\Phi\,V^\mu+(\phi^\dagger\phi)\,V^\dagger_\mu V^\mu$} &        & $-$      & $-$ & \\
 &                                        & \cmark & $\times$ & $\times$ & \\
\cmidrule(l){2-6}
 & $\phi\,\partial_\mu\Phi\,V^\mu+(\phi^\dagger\phi)\,\Phi^\dagger\Phi$   &        & $\times$ & $\times$ & \\
\bottomrule
\end{tabular}}
\end{table}

\section{Four Fermion Operators}\label{sec:fourferm}

The same logic of section \ref{sec:dispsigns} can also be applied to four-fermion operators describing elastic $2\rightarrow2$ scattering~\cite{Gu:2020thj,Azatov:2021ygj,Remmen:2022orj,PhysRevD.105.036006}. Before generalizing, let us be concrete and focus on the scattering of four right-handed electrons:
\begin{equation}
\label{eq:dispee}
    -8c_{ee} = \left.\frac{d\tilde{\mathcal{A}}_{e_R \bar{e}_R}}{ds}\right|_{s=0} = \int_0^{\infty} \frac{ds}{\pi s}\left(\sigma^{e_R \bar{e}_R} - \sigma^{e_R e_R}\right) + c_{\infty}\,.
\end{equation}
where $c_{ee}$ is coefficient of the operator $ (\overline{e}_R\gamma_\mu e_R)(\overline{e}_R\gamma_\mu e_R)$. Once again we have a positive sign for $c_{ee}$ only if a contribution to the doubly charged channel exists. A heavy scalar, $S$, coupling to same chirality fermions has to do so (at the renormalizable level) through $S\overline{\psi}\psi^c$ which means that tree-level contributions to $\overline{L}L \overline{L}L$ and $\overline{R}R \overline{R}R$ scatterings will always result in the doubly charged channel and therefore give rise to positive WCs. This is indeed the case by inspection of the tree-level dictionary~\cite{deBlas:2017xtg}, where all scalar extensions give rise to positive $c_{ee,dd,uu,\ell\ell}$.  The operators involving the quark doublet do not do so by themselves because they contribute to the LHS of Eq.~\eqref{eq:dispee} through the linear combination $c^{(1)}_{qq}+c^{(3)}_{qq}$. This combination is positive for scalar extensions.

A heavy vector, $V_\mu$, can also generate these operators at tree-level, with the linear coupling of the form $V_\mu \overline{\psi}_{L,R}\gamma^\mu\psi_{L,R}$, which results in a non-zero $c_{\infty}$. The boundary term in this case has a fixed positive sign, since $\mathcal{A}=\frac{-gs}{t-M_V^2}$. Due to this and the absence of the doubly charged channel, all heavy vectors result in a negative $c_{ee,dd,uu,\ell\ell}$~\cite{deBlas:2017xtg}. This different behaviour according to the spin of the UV was identified in~\cite{PhysRevD.105.036006}.

\subsection{Four-fermions at one-loop}
As for the Higgs couplings, at one-loop the situation complicates significantly. Following the tree-level exploration, let us consider the scattering of fermions of the same chirality, i.e., mediated by four-fermion operators of the type $(\overline{L}L)^2$ or $(\overline{R}R)^2$. We will focus first on only one family of fermions for simplicity.

We may generically write this class of operators as $\bar{\psi}^i_X\gamma_\mu \psi_X^j \bar{\psi}_X^k \gamma^\mu \psi_X^l$, with $X=L,R$ and $\psi$ any SM fermion, with $i,j,k,l$ denoting collectively flavor and gauge indices. 
The scattering $\bar{\psi_i}\psi_j\to \bar{\psi}_l \psi_k$ shares the same structure for any $\psi$, only changing SU(3)/SU(2) components. Scattering the same component, i.e.\ $i=j=k=l$, the following dispersion relation can be obtained:
\begin{equation}
\label{eq:disp_rel_fermions}
    -N_{\psi} c_{\psi\psi} = \frac{d\mathcal{A}^{\psi\bar{\psi}}}{ds}\bigg|_{s=0} = \int \frac{ds}{\pi s}(\sigma^{\psi\overline{\psi}} - \sigma^{\psi\psi})  +c_\infty,
\end{equation}
with $N_{\psi}>0$ a factor which depends on the particular fermion $\psi$. 
The only exception to the form of Eq.~\eqref{eq:disp_rel_fermions} is for the scattering of the quark doublet $q_L$, for which the scattering of the first gauge component only allows the extraction of the combination of coefficients $c_{\psi\psi}=c_{qq}^{(1)}+c_{qq}^{(3)}$. These can still be disentangled by considering the amplitude $(\bar{q})_i q_j\to(\bar{q})_iq_j$, with $i\neq j$~\cite{Azatov:2021ygj}. 

To study the instances in which information on the sign of $c_{\bar{\psi}\psi}$ can be extracted, let us start by considering UV extensions with fermions and scalars and introduce the generic notation
\begin{equation}
\label{eq:generalYuks}
    \mathcal{L}\supset y_{\mathrm{NP}} T_{iAB} \,\overline{\psi}_i F_A S_B,
\end{equation}
where $F,S$ represent fermions or scalars respectively (heavy or light), $y_{NP}$ is the new physics coupling and $T$ is the Clebsch-Gordan tensor (to be understood as a tensor product of SU(3)$\otimes$SU(2)).

For 4-fermion operators our approach is made simpler than in the case of Higgs couplings since only box diagrams can contribute at $\mathcal{O}(y^4_{NP})$.\footnote{There is an exception for models that can receive a contribution with the same coupling dependence through canonical normalization. However, in these cases the same operator must be generated at tree-level.} These contributions are illustrated in Fig.~\ref{fig:box-diagrams}. Furthermore, $c_{\infty}=0$ for all fermion and scalar extensions.

To keep the main text concise, the discontinuities and Lagrangians (beyond Eq.~\eqref{eq:generalYuks}) relevant for the discussion of this section, are presented in Appendices~\ref{app:4fermions}, \ref{app:4fermionsvectors} and \ref{app:4fermionvectorscalar}.

\usetikzlibrary{arrows.meta, decorations.markings}

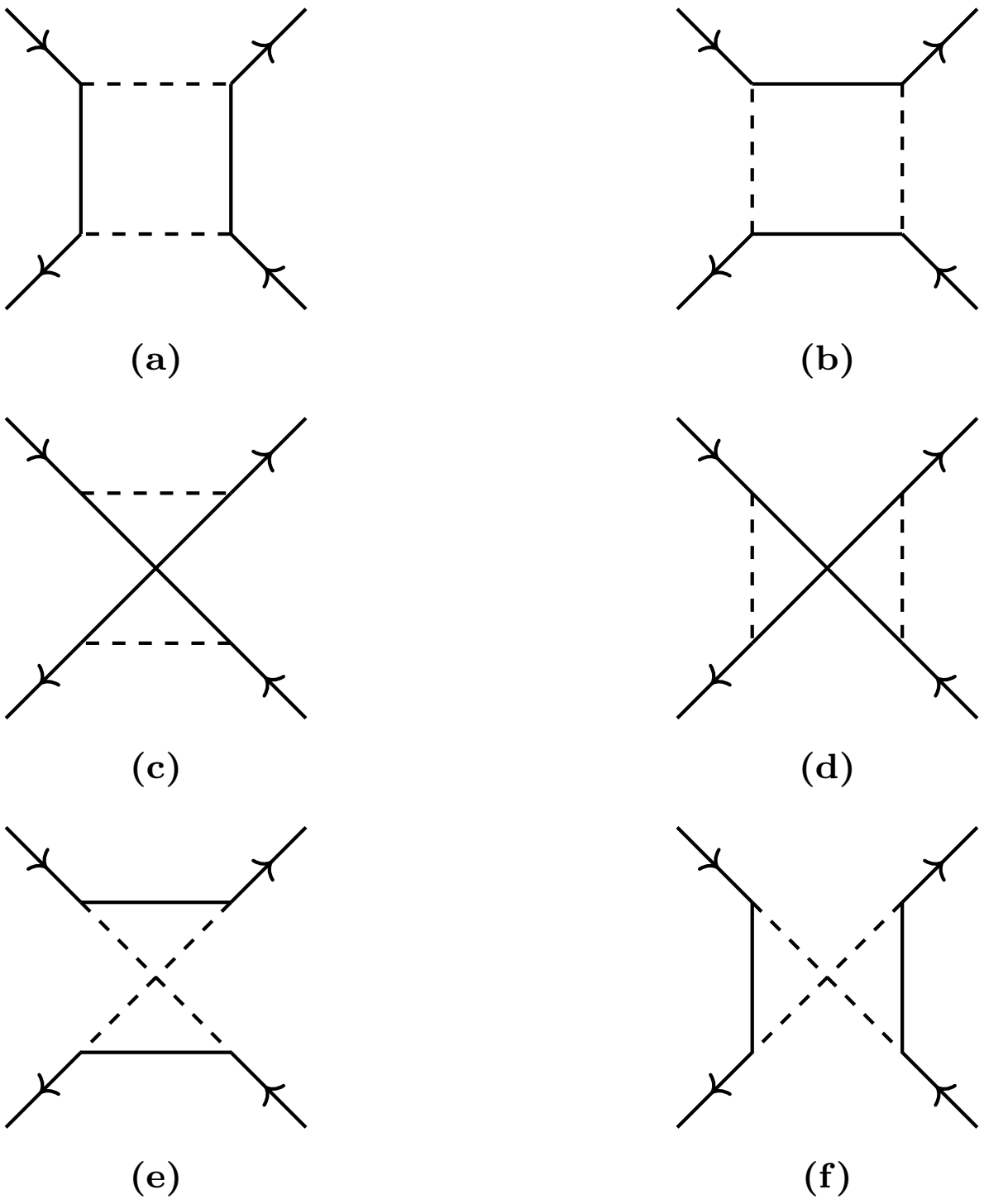
\begin{figure}[htbp]
  \centering
  \tikzset{
    bfext/.style={thick, postaction={decorate},
      decoration={markings, mark=at position 0.55 with {\arrow{>}}}},
    bffint/.style={thick},
    bfscal/.style={thick, dashed},
  }

  \begin{subfigure}[b]{0.3\textwidth}
    \centering
    \begin{tikzpicture}[scale=0.6]
      \coordinate (p1) at (-1, 1);  \coordinate (p2) at (1, 1);
      \coordinate (p3) at (1,-1);   \coordinate (p4) at (-1,-1);
      \draw[bfext] (-2, 2) -- (p1);
      \draw[bfext] (p2) -- (2, 2);
      \draw[bfext] (p4) -- (-2,-2);
      \draw[bfext] (2,-2) -- (p3);
      \draw[bfscal] (p1) -- (p2);
      \draw[bffint] (p2) -- (p3);
      \draw[bfscal] (p3) -- (p4);
      \draw[bffint] (p1) -- (p4);
    \end{tikzpicture}
    \caption{}
    \label{fig:diag-a}
  \end{subfigure}
  \hspace{1.5em}
  \begin{subfigure}[b]{0.3\textwidth}
    \centering
    \begin{tikzpicture}[scale=0.6]
      \coordinate (p1) at (-1, 1);  \coordinate (p2) at (1, 1);
      \coordinate (p3) at (1,-1);   \coordinate (p4) at (-1,-1);
      \draw[bfext] (-2, 2) -- (p1);
      \draw[bfext] (p2) -- (2, 2);
      \draw[bfext] (p4) -- (-2,-2);
      \draw[bfext] (2,-2) -- (p3);
      \draw[bffint] (p1) -- (p2);
      \draw[bfscal] (p2) -- (p3);
      \draw[bffint] (p3) -- (p4);
      \draw[bfscal] (p4) -- (p1);
    \end{tikzpicture}
    \caption{}
    \label{fig:diag-b}
  \end{subfigure}

  \vspace{0.6em}

  \begin{subfigure}[b]{0.3\textwidth}
    \centering
    \begin{tikzpicture}[scale=0.6]
      \coordinate (p1) at (-1, 1);  \coordinate (p2) at (1, 1);
      \coordinate (p3) at (1,-1);   \coordinate (p4) at (-1,-1);
      \draw[bfext] (-2, 2) -- (p1);
      \draw[bfext] (p2) -- (2, 2);
      \draw[bfext] (p4) -- (-2,-2);
      \draw[bfext] (2,-2) -- (p3);
      \draw[bfscal] (p1) -- (p2);
      \draw[bfscal] (p3) -- (p4);
      \draw[bffint] (p1) -- (p3);
      \draw[bffint] (p2) -- (p4);
    \end{tikzpicture}
    \caption{}
    \label{fig:diag-c}
  \end{subfigure}
  \hspace{1.5em}
  \begin{subfigure}[b]{0.3\textwidth}
    \centering
    \begin{tikzpicture}[scale=0.6]
      \coordinate (p1) at (-1, 1);  \coordinate (p2) at (1, 1);
      \coordinate (p3) at (1,-1);   \coordinate (p4) at (-1,-1);
      \draw[bfext] (-2, 2) -- (p1);
      \draw[bfext] (p2) -- (2, 2);
      \draw[bfext] (p4) -- (-2,-2);
      \draw[bfext] (2,-2) -- (p3);
      \draw[bfscal] (p1) -- (p4);
      \draw[bfscal] (p2) -- (p3);
      \draw[bffint] (p1) -- (p3);
      \draw[bffint] (p2) -- (p4);
    \end{tikzpicture}
    \caption{}
    \label{fig:diag-d}
  \end{subfigure}

  \vspace{0.6em}

  \begin{subfigure}[b]{0.3\textwidth}
    \centering
    \begin{tikzpicture}[scale=0.6]
      \coordinate (p1) at (-1, 1);  \coordinate (p2) at (1, 1);
      \coordinate (p3) at (1,-1);   \coordinate (p4) at (-1,-1);
      \draw[bfext] (-2, 2) -- (p1);
      \draw[bfext] (p2) -- (2, 2);
      \draw[bfext] (p4) -- (-2,-2);
      \draw[bfext] (2,-2) -- (p3);
      \draw[bffint] (p1) -- (p2);
      \draw[bffint] (p3) -- (p4);
      \draw[bfscal] (p1) -- (p3);
      \draw[bfscal] (p2) -- (p4);
    \end{tikzpicture}
    \caption{}
    \label{fig:diag-e}
  \end{subfigure}
  \hspace{1.5em}
  \begin{subfigure}[b]{0.3\textwidth}
    \centering
    \begin{tikzpicture}[scale=0.6]
      \coordinate (p1) at (-1, 1);  \coordinate (p2) at (1, 1);
      \coordinate (p3) at (1,-1);   \coordinate (p4) at (-1,-1);
      \draw[bfext] (-2, 2) -- (p1);
      \draw[bfext] (p2) -- (2, 2);
      \draw[bfext] (p4) -- (-2,-2);
      \draw[bfext] (2,-2) -- (p3);
      \draw[bffint] (p1) -- (p4);
      \draw[bffint] (p2) -- (p3);
      \draw[bfscal] (p1) -- (p3);
      \draw[bfscal] (p2) -- (p4);
    \end{tikzpicture}
    \caption{}
    \label{fig:diag-f}
  \end{subfigure}

  \caption{One-loop box contributions for 4 fermion scattering. Internal lines can be heavy or light and dashed lines correspond to scalars or vectors.}
  \label{fig:box-diagrams}
\end{figure}

\subsubsection{Single-field extensions}
\subsubsection*{Heavy fermion}
For a UV extension with only one heavy fermion, hence with $S$ in Eq.~\eqref{eq:generalYuks} being the SM Higgs, the possible topologies to be generated are (a) through (d) from Fig.~\ref{fig:box-diagrams}.  The crossed diagrams (e) and (f) would need a real scalar, not present in the SM. Diagrams (c) and (d) can only be generated if the heavy fermion is real.\footnote{If the heavy fermion is real, it may generate the Weinberg operator at tree-level and result in an extra contribution from the EFT coming from the double insertion of this operator with fixed negative sign. There will also be a logarithmic contribution from the renormalization of the 4-fermion operator triggered by the double insertion of the Weinberg operator.  Our statements on the sign of the WC are therefore only valid at the matching scale. However, given that the Weinberg operator is phenomonologically small, this effect will not play an important role in any phenomenological discussion.} From the explicit results in Eqs.~\eqref{eq:appheavyfermionlightscalar}, one can conclude that the mass configuration of a heavy fermion and a light scalar leads always to a positive sum of discontinuities. In conclusion, $c_{\psi\psi}\leq0$ for any single fermion extension.

\subsubsection*{Heavy scalar}
In the case of UV extensions with a heavy scalar the only possible topologies to be generated are (a) and (b). Diagrams (c) and (d) need a real fermion which the SM does not contain and (e) and (f) need a real scalar, which cannot couple linearly to SM fermions, at the renormalizable level. This means that a heavy scalar extension, at one-loop, results in $\sigma^{\psi\psi}=0$, since only diagrams c) to f) contribute to it. Consequently $c_{\psi\psi}\leq0$ at one-loop again for every single-scalar extension.

In Tab.~\ref{tab:4f-scalarsfermions}, we show the explicit results of the matching of \emph{Granada} scalars and fermions at one-loop to the 4-fermion operators of interest. We see that while at tree-level the coefficients can get a positive contribution, at one-loop it is fixed to be always negative, as predicted. We do not show scalar extensions that have tree-level contributions but no extra loop-level effects, such as $S_2$, which results in a positive $c_{ee}$ at tree-level but no other 4-fermion operator at loop-level.

{\setlength{\tabcolsep}{6pt}
\setlength{\LTleft}{0pt plus 1fill}
\setlength{\LTright}{0pt plus 1fill}
\setlength{\defaultaddspace}{5pt}   
\begin{longtable}{@{} l c c c c @{}}
\toprule
Field
 & $c_{ee}$
 & $c_{dd}$
 & $c_{uu}$
 & $c_{\ell\ell}$ \\
\midrule
\endfirsthead
\toprule
Field
 & $c_{ee}$
 & $c_{dd}$
 & $c_{uu}$
 & $c_{\ell\ell}$ \\
\midrule
\endhead
\midrule
\multicolumn{5}{r}{\footnotesize\itshape continued on next page} \\
\endfoot
\bottomrule
\addlinespace
\caption{One-loop matching contributions to the four-fermion
coefficients $c_{ee}$, $c_{dd}$, $c_{uu}$ and $c_{\ell\ell}$ for heavy scalars and heavy fermions.
All entries are rescaled by $1/(16\pi^2 M^2)$, with $M$ the mass of the heavy field. Entries with
$\mathrm{Tree}_+$, denote a tree-level contribution with a fixed positive sign. Scalars that only have a tree-level contribution and no new loop-level effects are not included in this list.}
\label{tab:4f-scalarsfermions}
\endlastfoot
$\varphi$
 & $-\dfrac{y_{\varphi e}^2\,\bar y_{\varphi e}^2}{4}$
 & $-\dfrac{y_{\varphi d}^2\,\bar y_{\varphi d}^2}{4}$
 & $-\dfrac{y_{\varphi u}^2\,\bar y_{\varphi u}^2}{4}$
 & $-\dfrac{y_{\varphi e}^2\,\bar y_{\varphi e}^2}{8}$ \\ \addlinespace
$\omega_1$
 & $-\dfrac{3\,y_{eu\omega_1}^2\,\bar y_{eu\omega_1}^2}{8}$
 & $-\dfrac{y_{du\omega_1}^2\,\bar y_{du\omega_1}^2}{4}$
 & $-\dfrac{2\,y_{du\omega_1}^2\,\bar y_{du\omega_1}^2 + y_{eu\omega_1}^2\,\bar y_{eu\omega_1}^2}{8}$
 & $-\dfrac{3\,y_{ql\omega_1}^2\,\bar y_{ql\omega_1}^2}{8}$ \\ \addlinespace
$\omega_4$
 & $-\dfrac{3\,y_{ed\omega_4}^2\,\bar y_{ed\omega_4}^2}{8}$
 & $-\dfrac{y_{ed\omega_4}^2\,\bar y_{ed\omega_4}^2}{8}$
 & $\mathrm{Tree}_+$
 & $0$ \\ \addlinespace
$\Pi_1$
 & $0$
 & $-\dfrac{y_{\Pi_1}^2\,\bar y_{\Pi_1}^2}{4}$
 & $0$
 & $-\dfrac{3\,y_{\Pi_1}^2\,\bar y_{\Pi_1}^2}{8}$ \\ \addlinespace
$\Pi_7$
 & $-\dfrac{3\,y_{eq\Pi_7}^2\,\bar y_{eq\Pi_7}^2}{4}$
 & $0$
 & $-\dfrac{y_{lu\Pi_7}^2\,\bar y_{lu\Pi_7}^2}{4}$
 & $-\dfrac{3\,y_{lu\Pi_7}^2\,\bar y_{lu\Pi_7}^2}{8}$ \\ \addlinespace
$\zeta$
 & $0$ & $0$ & $0$
 & $-\dfrac{15\,y_{ql\zeta}^2\,\bar y_{ql\zeta}^2}{8}$ \\ \addlinespace
$\Omega_1$
 & $0$
 & $-\dfrac{3\,y_{ud\Omega_1}^2\,\bar y_{ud\Omega_1}^2}{16}$
 & $-\dfrac{3\,y_{ud\Omega_1}^2\,\bar y_{ud\Omega_1}^2}{16}$
 & $0$ \\ \addlinespace
$\Phi$
 & $0$
 & $-\dfrac{11\,y_{dq\Phi}^2\,\bar y_{dq\Phi}^2}{72}$
 & $-\dfrac{11\,y_{uq\Phi}^2\,\bar y_{uq\Phi}^2}{72}$
 & $0$ \\ \addlinespace
 $N$
 & $0$ & $0$ & $0$ & $-\dfrac{5\,\lambda_{N}^2\,\bar\lambda_{N}^2}{8}$ \\ \addlinespace
$E$
 & $0$ & $0$ & $0$ & $-\dfrac{\lambda_{E}^2\,\bar\lambda_{E}^2}{8}$ \\ \addlinespace
$\Delta_1$
 & $-\dfrac{\lambda_{\Delta_1}^2\,\bar\lambda_{\Delta_1}^2}{4}$ & $0$ & $0$ & $0$ \\ \addlinespace
$\Delta_3$
 & $-\dfrac{\lambda_{\Delta_3}^2\,\bar\lambda_{\Delta_3}^2}{4}$ & $0$ & $0$ & $0$ \\ \addlinespace
$\Sigma$
 & $0$ & $0$ & $0$ & $-\dfrac{9\,\lambda_{\Sigma}^2\,\bar\lambda_{\Sigma}^2}{128}$ \\ \addlinespace
$\Sigma_1$
 & $0$ & $0$ & $0$ & $-\dfrac{5\,\lambda_{\Sigma_1}^2\,\bar\lambda_{\Sigma_1}^2}{128}$ \\ \addlinespace
$Q_1$
 & $0$ & $-\dfrac{\lambda_{dQ_1}^2\,\bar\lambda_{dQ_1}^2}{4}$ & $-\dfrac{\lambda_{uQ_1}^2\,\bar\lambda_{uQ_1}^2}{4}$ & $0$ \\ \addlinespace
$Q_5$
 & $0$ & $-\dfrac{\lambda_{Q_5}^2\,\bar\lambda_{Q_5}^2}{4}$ & $0$ & $0$ \\ \addlinespace
$Q_7$
 & $0$ & $0$ & $-\dfrac{\lambda_{Q_7}^2\,\bar\lambda_{Q_7}^2}{4}$ & $0$\\
\end{longtable}}

\subsubsection*{Heavy vectors}
A complex heavy vector generates diagrams (a) and (b) and, from Eqs.~\eqref{eq:vectorlightfermion}, will result in a positive sum of contributions and $c_{\psi\psi}\leq0$. On the other hand a real heavy vector can also generate diagrams (e) and (f) and these will contribute to a positive WC. However, the coupling between a real heavy vector and two SM fermions must involve the same fermions (neglecting flavour) and therefore this coupling would have already resulted in a tree-level negative contribution to $c_{\psi\psi}$.

\subsubsection{Multi-field extensions}
\subsubsection*{2-field scalar-fermion extensions and magic zeros}
The list of discontinuities for each diagram of Fig.~\ref{fig:box-diagrams} is collected in Appendix \ref{app:4fermions} in the case that every internal propagator is massive. As in the previous section, we will consider all heavy particles to be degenerate and comment on the role of arbitrary mass configurations in wrapping up.
Starting off with two field extensions, when both of them are complex, only diagrams (a) and (b) are generated, which generate only $\sigma^{\psi\bar{\psi}}$ resulting in $c_{\psi\psi}\leq0$. 

Instead, if either the fermion or the scalar is real, diagrams (c) and (d) or (e) and (f) respectively can also be generated. 
From inspection of the discontinuities in Eqs.~\eqref{eq:disc4fermions}, it is possible to find a complete cancellation that results in a vanishing WC for specific conditions on the Clebsch-Gordan tensors. For a real fermion (scalar) in representation R and a complex scalar (fermion) in the representation C, the sum of the discontinuities of diagrams a+b+c+d (a+b+e+f) vanishes if
\begin{equation}
\label{eq:magiczerocondition}
    T^*_{iCR_1} T_{iCR_2}=T^*_{iCR_2} T_{iCR_1}\,,
\end{equation}
where $T_{iCR}$ is the Clebsch-Gordan tensor introduced in Eq.~\eqref{eq:generalYuks} and the $i$ index, which is not summed over, corresponds to the SM field gauge component being scattered\footnote{Note that such a cancellation was not observed in the Higgs couplings, because the discontinuities are not exactly the same between diagrams a) and b) in \eqref{eq:resultsdiagbox}.}.

An example for when this condition is satisfied is when the sets $(i,C,R)$ contain a singlet for both $SU(2)$ and $SU(3)$. In particular, since $e_R$ is a singlet of both groups, the contribution for $c_{ee}$ is always zero for any couplings of a two-field extension which includes a real heavy particle. These zeros are non-trivial since individual diagrams are generated and can therefore be classified as \emph{magic} zeros, following the discussion on unexpected vanishing contributions in previous literature \cite{Arkani-Hamed:2021xlp,Craig:2021ksw,DelleRose:2022ygn,Guedes:2024vuf}; refs.~\cite{Toma:2013zsa,Arnan:2016cpy,Arnan:2019uhr,Cepedello:2023yao} also identified similar zeros in 4-fermion operators. A thorough exploration of these zeros will be published in a future work~\cite{Author:2026wip}.

When the condition of Eq.~\eqref{eq:magiczerocondition} is not satisfied one can show, from the results of Eq.~\eqref{eq:condition}, that the gauge contraction for a+b is greater than the one for c+d or e+f, which results once again in $c_{\psi\psi}\leq0$.

\subsubsection*{$N$-field extensions}
For extensions with more than two fields, diagrams (c) to (f)\footnote{If only diagrams (a) and (b) are generated the WC is negative since there is only the positive sign discontinuity, see Eqs.~\eqref{eq:disc4fermions}.} can be present even if all heavy fields are complex. As will be discussed from a symmetry perspective, for this to occur one of the following combination of schematic couplings must be present: $y_1 \overline{F}_1 \psi S$ and $y_2 \overline{F}_2 \psi S^\dagger$ or $y'_1 \overline{\psi} F S_1$ and $y'_2 \overline{\psi} F^c S_2$, where gauge contractions were suppressed for simplicity and $F(S)_i$ describes the flavour $i$ of the heavy fermion (scalar) and $\psi$ the external light SM fermion.

The argument holds similarly for the combination of $\{ y_1,y_2\}$ or $\{ y'_1,y'_2\}$, so we will be explicit with the unprimed case. Diagrams (a) and (b) are proportional to $y^4_1$ or $y_2^4$, whereas (e) and (f) ((c) and (d) for the primed combination) can be generated in two different ways (two different gauge contractions) proportional to $y^2_1y_2^2$. Since the kinematic numerical factors are the same across all discontinuities (see Eqs.\eqref{eq:disc4fermions} for $i=j=1$), the right hand side of Eq.~\eqref{eq:disp_rel_fermions} is proportional to:
\begin{equation}
\label{eq:res_3fields}
    \langle M_1 M_1\rangle |y_1|^4 + \langle M_2 M_2\rangle |y_2|^4 - (\langle M_2^* M_1\rangle +\langle M_1^* M_2\rangle)|y_1|^2|y_2|^2,
\end{equation}
where we have defined $[M_i]_{S_1S_2}\equiv T^{(i),*}_{1FS_1} T^{(i)}_{1FS_2}$ and the scalar product $\langle A B\rangle\equiv A^*_{ij}B_{ij}$, with $T^{(i)}$ the Clebsch-Gordan tensor associated to the coupling $y_i$. 
The combination in Eq.~(\ref{eq:res_3fields}) is always positive as long as:
\begin{equation}
     \langle M_1 M_1\rangle \langle M_2 M_2\rangle \geq \frac{1}{4}(\langle M_2^* M_1\rangle +\langle M_1^* M_2\rangle)^2.
\end{equation}
Using the Cauchy-Schwarz inequality:
\begin{equation}
    (\langle M_2^* M_1\rangle +\langle M_1^* M_2\rangle)^2 = [2 \mathrm{Re}\langle M_2^* M_1\rangle]^2 \leq [2 |\langle M_2^* M_1\rangle|]^2 \leq 4 \langle M_1 M_1\rangle \langle M_2 M_2\rangle.
\end{equation}
Therefore, $c_{\psi\psi}\leq0$.

As in the case of Higgs scattering, there exists a selection rule for models that can generate diagrams (c) to (f) and consequently a non-vanishing $\sigma^{\psi\psi}$. Indeed, we can again see $y_1$ (or $y'_1$) as a spurion of the $U(1)_\psi$ symmetry present in the free Lagrangian. In order to generate $\sigma^{\psi\psi}$ through diagrams (c)-(f), there needs to be a $\Delta\psi=2$ tree-level process (at order $y_{NP}^2$ in the spurion), $\psi\psi\rightarrow X$, with $X$ a two-heavy particle state. This requires a real $F$ or $S$, or the combination of couplings $y_1y_2$ or $y'_1 y'_2$. We point the reader to the Higgs coupling section where this symmetry understanding is described in more detail. 

There is however an additional subtlety in this case.  The negative condition holds when the diagrams generated are a+b+c+d or a+b+e+f, \emph{i.e.}\ when the $\Delta\psi=2$ process is $\psi\psi\rightarrow X$ with $X$ two heavy scalars or two heavy fermions respectively. In the one-loop diagrams the difference between the two is the spin of the particle in the crossed propagator connecting two $\psi$ fields. When the UV contains both processes with $X$ scalars and fermions, all diagrams (a) to (f) are generated and nothing can be said in general about the sign of $c_{\psi\psi}$. This requires at least 3 heavy fields.

\subsubsection*{Heavy vectors and fermions}
The discontinuities for this case are collected in Appendix \ref{app:4fermionsvectors}.

Let us start once again with the 2-field extension case. With both fields complex, only diagrams (a) and (b) are generated and therefore $c_{\psi\psi}\leq0$. For a real fermion, generating diagrams a+b+c+d the situation resembles what happened for scalars.  If the Clebsch-Gordan tensors, defined in Eq.~\eqref{eq:lagvecfermion}, respect the condition in Eq.~\eqref{eq:magiczerocondition} the contributions from a+b will cancel with c+d resulting in a zero, $c_{\psi\psi}=0$. If the condition is not respected, from Eq.~\eqref{eq:condition}, the sum of the contributions of the different discontinuities is fixed to result in $c_{\psi\psi}\leq0$. Instead if it is the vector that is real, and the relevant diagrams are a+b+e+f, nothing can be said in full generality about the sign of the sum of the discontinuities. 

For $N-$field extensions, because diagrams (e) and (f) do not have the same numerical kinematic factors as the other diagrams, nothing can be said in full generality. However, it remains valid that for theories where only diagrams (a) through (d) are generated one finds $c_{\psi\psi}\leq0$. 

\subsubsection*{Heavy vector, fermion and scalar}
There can also be contributions to 4-fermion operators through diagrams involving vectors, fermion and scalars, as illustrated in Fig.~\ref{fig:box-diagrams-mixed-vector-scalars}.  The corresponding discontinuities are collected in Appendix~\ref{app:4fermionvectorscalar}. Note that these contributions do not exist in isolation. The fact that theory contains couplings to the scalar and vector means that it will also have contributions considered before in the fermion-vector and fermion-scalar subsections. Here we comment on the sign of the mixed diagram.

For theories where only diagrams (a) and (b) are generated, the discontinuities are positive resulting in $c_{\psi\psi}\leq0$, which is the case for 3-field extensions with all complex fields. 
If any of the crossed diagrams, (c) through (f), are generated, nothing can be stated about the sign of $c_{\psi\psi}$.

\subsubsection{General masses}
The mapping for multi-field extensions has been laid out for the degenerate case where all heavy particles have the same mass. Here, we revisit the instances in which a negative sign for the WC was derived and verify whether they hold for arbitrary heavy masses. For all cases where a sign was derived because $\sigma^{\psi\psi}=0$, the conclusions hold for arbitrary mass configurations; the cross-sections are positive and the way they contribute to the cross-section is defined by the dispersion relation, regardless of the values of the masses of the internal heavy fields.

However, when the argument was based on $\sigma^{\psi\bar{\psi}}\geq\sigma^{\psi\psi}$, different mass configurations will affect the results. That is because both cross-sections obtain contributions from different diagrams. While in the limit of degenerate masses, any contribution must be $\propto1/M^2$, with different masses, more complicated functions of the masses can be given by the different diagrams, resulting in different weights for the presented discontinuities.

Let us take as an example the scalar-fermion extensions. If the UV scenario generates diagrams a+b+e+f (of Fig.~\ref{fig:box-diagrams}), as is the case if a real scalar is present for instance, the derived sign is still correct for arbitrary masses. This follows from the fact that the loop function for diagrams e) and f) is the same as that for diagrams a) and b) up to an overall minus sign, $K^{AB}(M_j)=-K^{EF}(M_j)$. As such the final result of the WC will be proportional to $K^{AB}(M_j)(T^{AB}-T^{EF})$, where $T^I$ corresponds schematically to the gauge contraction associated to diagrams $\{I\}$. Since $T^{AB}\geq T^{EF}$, see Eq.~\eqref{eq:condition}, $c_{\psi\psi}\leq0$ will hold for arbitrary masses. Indeed in case of equality of the gauge structures, the resulting zero will be independent of the masses of the heavy fermions and scalars.

When the UV generates diagrams a+b+c+d the kinematical factors are no longer the same. In case there are only two different heavy masses, $M_f$ for the fermions and $M_s$ for the scalars, the sum of the contribution of the diagrams can be factorized as $(K^{AB}(M_f,M_s)+K^{CD}(M_f,M_s))T^{AB}$, where we took $T^{CD}=T^{AB}$, the largest value the gauge contraction can take ($T^{CD}\leq T^{AB}$).\footnote{This maximizes the effects of diagrams c) and d) which contribute to a positive WC.} With this we find that the sum of the loop-functions is always positive for $M_S^2>M_F^2$, and therefore $c_{\psi\psi}\leq0$; for $M_F^2>M_S^2$ nothing can be said in generality. Note that the zero for the a+b+c+d diagrams is therefore only valid in the limit of mass degeneracy. 

For vector-fermion extensions, the arguments are similar. For theories that generate only diagrams a) and b), the negativity of the WC is valid for arbitrary masses. Unlike for scalar-fermion extensions, nothing can be said for theories which generate a+b+e+f, even in the degenerate limit. For theories resulting in a+b+c+d, the conclusions are the same as before, for two different masses, $c_{\psi\psi}\leq0$ for $M_V^2>M_F^2$, where $M_V$ is the mass of the vectors.

\subsection{The Zodiac chart of 4-fermions}
As in the Higgs couplings section, Tab.~\ref{tab:summary4fermions} collects all the results and arguments presented in this section to map signs of 4-fermion $(\overline{L} L)^2$ and $(\overline{R}R)^2$ operators to specific UV patterns. Our connection of specific diagrams that contribute to different signs of the WC allows for the construction of the UV theories that can generate them.

For single-field extensions, with the heavy field a scalar, a fermion or a vector, we always find at loop-level $c_{\psi\psi}\leq0$.  Recall that this would not be the case in general for a real vector, but since such particle would necessarily produce the coefficient at tree-level we neglect this case.

For multi-field fermion-scalar extensions, theories which only generate diagrams a+b+e +f (Fig.~\ref{fig:box-diagrams}) will always generate $c_{\psi\psi}\leq0$ for any masses. To break this condition, a theory must generate a+b+c+d, which necessitate a fermion propagator connecting the same external fermion. As we discussed above, one needs $\Delta\psi$ broken by two units at order $y_{NP}^2$ for this to happen (for $\sigma^{\psi\psi}\neq0$). Furthermore, diagrams c) and d) also require fermion number violating (FNV) interactions. That is because it is a fermion connecting the two SM $\psi$ fermions in c) and d), meaning that the tree-level $\Delta\psi=2$ process must be $\psi\psi\rightarrow \Phi \Phi$, $\Phi$ a heavy scalar.

In case these conditions are met, for degenerate masses or if $M_S>M_F$ (when there are two scales in the theory, the scalars and fermion masses), $c_{\psi\psi}\leq0$ is still enforced. For more general mass configurations, or if the UV contains both $\psi\psi\rightarrow \Phi \Phi$ and $\psi\psi\rightarrow \Psi \Psi$, with $\Psi$ a heavy fermion, no sign condition can be derived.

Fermion-vector theories will have a fixed $c_{\psi\psi}\leq0$ if only diagrams a) and b) are generated, for arbitrary masses, which happens for instance for complex 2-field scenarios. If c+d can be generated, which involves again 
mediating fermion number violation at order $y_{NP}^2$,
$c_{\psi\psi}\leq0$ only for degenerate masses or if $M_V>M_F$; for more general mass configurations nothing can be said. If e+f are generated, in the case of a real vector or a theory with the two couplings $(V_{\mu} \overline{\Psi_1}\gamma^\mu\psi+V_{\mu} \overline{\Psi_2}\gamma^\mu\psi)$, nothing can be said regardless of the mass configuration.

\begin{table}[t]
\centering
\small
\caption{Summary of the signs of the 4-fermion $(\overline{L}L)^2$ and $(\overline{R}R)^2$ coefficients generated by different UV couplings at one-loop. The column $\Fb$ identifies theories for which the UV breaks $U(1)_\psi$ by two units at tree level ($\psi\psi\to X$ with $X$ heavy multi-particle state), a necessary condition for $\sigma^{\psi\psi}\neq 0$, which is a necessary, but not sufficient, condition for $c_{\psi\psi} > 0$ in the absence of the boundary term. The symbol $-$ corresponds to coupling structures which result in a negative WC; if accompanied by a $^*$, there are some conditions that must be met for the negativity statement, which are present in the Notes column. The symbol $\times$ corresponds to cases where no general statement can be derived. Statements about vectors should be understood regarding only the specific coupling and not a complete UV theory.}
\label{tab:summary4fermions}
\vspace{0.5em}
\renewcommand{\arraystretch}{1.25}
\makebox[\textwidth][c]{\begin{tabular}{l l c c l}
\toprule
Fields & Couplings & $\Fb$ & $c_{\psi\psi}$ & Notes \\
\midrule
Scalar, $\Phi$ & $\Phi\,\overline{\psi}\psi^c$ &  & $-$ & $+$ at tree level \\
\midrule
Fermion, $\Psi$ & $\phi\overline{\psi}\Psi$ & & $-$ & \\
\midrule
Vector, $V_\mu$ & $V_\mu\overline{\psi}\gamma^\mu\psi$ & & $-$ & \\
\midrule
\multirow{4}{*}{\shortstack[l]{Scalar and\\ fermion}}
 & \multirow{4}{*}{$\Phi\,\overline{\Psi}\psi$} &        & $-$   & Arbitrary masses \\
 &                                              & \cmark & $-^*$   & only $\psi\psi\rightarrow\Psi\Psi$: arbitrary masses \\
 &                                              & \cmark & $-^*$ & only $\psi\psi\rightarrow\Phi\Phi$: $-$ for same masses or $M_\Phi>M_\Psi$, else $\times$ \\
 &                                              & \cmark & $\times$ &Both $\psi\psi\rightarrow\Psi\Psi$ and $\psi\psi\rightarrow\Phi\Phi$ (all 6 diagrams)\\
\midrule
\multirow{2}{*}{\shortstack[l]{Vector and\\ fermion}}
 & \multirow{2}{*}{$V_\mu\overline{\Psi}\gamma^\mu\psi$} &        & $-$      & Arbitrary masses \\
 &                                                       & \cmark & $\times$    &  \\
\bottomrule
\end{tabular}}
\end{table}

\section{Discussion}
\label{sec:conclusions}

In this work we have systematically mapped patterns in the IR, in the form of signs of linear combinations of WCs, to classes of UV theories, defined by the spin of the new degrees of freedom and the specific coupling structures. To do so we started from dispersion relations, which arrange the matching of a WC into a difference (sum) of two cross-sections plus a boundary term at mass-dimension 6 (8). At dimension-8, the boundary term vanishes due to the Froissart-Martin bound and therefore the resulting sum must be positive, giving rise to the so-called positivity bounds. At dimension-6 no such general statement can be made.  Throughout this paper we therefore map the UV structures which can populate each side of the difference of cross-sections, resulting in definite signs for the associated WCs, including also the influence of the boundary term, where calculable.

The exercise of interpreting dispersion relations in terms of tree-level completions of the SM was performed in the past, concluding with the necessity of charged-2 state to generate a positive deviation in Higgs-vector couplings, Refs.~\cite{Low:2009di,Falkowski:2012vh}, and relating signs of 4-fermion operators with UV scenarios involving the exchange of a scalar or vector~\cite{PhysRevD.105.036006,Azatov:2021ygj}. These sum rules have also been used to strengthen bounds on the EFT parameter space~\cite{Bresciani:2026acy,Bresciani:2026usg}. At one-loop level, the situation is significantly more complicated~\cite{Gu:2020thj,Azatov:2021ygj}. As experimental precision increases a mapping of the IR to the UV must include effects beyond tree-level. The family of one-loop extensions is unbounded and therefore simply performing case-by-case one-loop matching is neither sufficient nor practical.

Our results for Higgs couplings and same-chirality four-fermion operators are presented in Tabs.~\ref{tab:summaryHiggs} and \ref{tab:summary4fermions} respectively. These include an arbitrary number of field extensions with heavy scalars, fermions and vectors. From inspection of the tables, one can see that the simpler models ($\leq2$-field extensions) broadly result in a negative sign for $2c_{\phi\Box}+c_{\phi D}$ and for $c_{\psi\psi}$, up to some caveats involving real fields. Therefore a measurement of a positive sign of any of these WCs points to very specific weakly-coupled UVs. Given that the dimension-6 sum rules involve the difference between the integral of two cross-sections, we also found the conditions in which these two integrals cancelled, giving rise to unexpected zeros in the IR~\cite{Author:2026wip}.

There are several directions in which it would be interesting to continue this exploration. We have not considered SM couplings. As we focused on loop-level effects, UV couplings need to be large enough to be measurable and in general larger than the SM couplings. However, SM couplings could still play a role in this context, particularly through renormalization group equations~\cite{Chala:2021pll,DasBakshi:2022mwk,Chala:2021wpj,Chala:2023jyx,Chala:2023xjy,Liao:2025npz}. Notably, contributions from RGEs imply that some operator was tree-level generated, which could provide an extra correlation to map IR to UV.

We have also only considered operators that contribute to Higgs couplings and same chirality four-fermion interactions. Other operators in the SMEFT contribute to elastic scatterings and therefore a similar analysis could be performed. The conclusions for those operators would not be as general.  For example, $(\overline{L}R)^2$ operators can be generated with both signs in vector extensions at tree-level.  Nonetheless, a systematic mapping could be envisioned.

Finally we have only studied the one-family limit of four-fermion operators, or equivalently the limiting case in which the UV couples only to one family.  As with the case of $c_{\phi D}$ in Higgs scattering, our conclusions would still hold for a linear combination of coefficients with different flavor indices (e.g. $[c_{\psi\psi}]_{ijji}$) as long as no `crossed' diagrams are generated .

Relations between the flavour entries could in principle follow from the dispersion relations~\cite{Remmen:2020vts,Bonnefoy:2020yee,Altmannshofer:2025lun} allowing for an even more complete mapping from IR to the UV.

\acknowledgments
We thank Lorenzo Ricci and Marc Riembau for useful discussions. This work is partially funded by the Eric \& Wendy Schmidt Fund for Strategic Innovation through the CERN Next Generation Triggers project under Grant Agreement No. SIF-2023-004. The work of PO is supported by the Italian Ministry of University and Research (MUR) via the FIS2 Consolidator Grant project FIS-2023-02106 -- QAXION (CUP: I53C25001880001). Chat-GPT was used as a putative referee.

\appendix

\section{Appendix: Calculation of discontinuities}
\label{app:intro}
In this appendix we report, for each diagram, the dispersive integrals of the discontinuities at positive and negative $s$, which correspond to $\sigma^{ab}$ and $\sigma^{a\bar{b}}$ in Eq.~\eqref{eq:ndispersion}. Results are given for each of the field-content assumptions and coupling combinations discussed in the main text.
The expressions for each diagram were computed using {\tt Package X}~\cite{Patel:2015tea,Patel:2016fam} and {\tt Feyncalc}~\cite{MERTIG1991345,Shtabovenko:2020gxv,Shtabovenko:2016sxi,Shtabovenko:2023idz,Shtabovenko:2016whf}, before extracting the discontinuities.
The total contribution for each scenario is split as:
\begin{align}
    \int \frac{ds}{\pi s} \sigma^{ij} &= A^{ij} + B^{ij}+ ...\nonumber\\
X^{ij}&=\frac{1}{2\pi i}\int \frac{ds}{s^2}\, \mathrm{Disc}(\mathcal{A}^{ij}_{(X)})|_{s>0}
\end{align}
where $X^{ij}$ is the integral of the discontinuity the amplitude of diagram $X$ in $s>0$ (equivalently for $X^{i\bar{j}}$ in $s<0$).
All the expressions were further crosschecked using {\tt Matchmakereft} ~\cite{Carmona:2021xtq} and {\tt SOLD} ~\cite{Guedes:2023azv,Guedes:2024vuf}. 

As explained in Section \ref{sec:dispsigns}, some of the diagrams including heavy vectors display a behaviour of $\mathcal{A}(s)$ in $s\to\infty$ that makes the boundary term $c_\infty$ divergent by itself.  We therefore evaluate the dispersion relation at finite contour, $\Lambda$. The resulting WC must be independent of the choice of contour radius thus $\Lambda$-dependent terms must cancel between the cross-section integrals and the boundary term. We explicitly verified this cancellation. The results in this section are therefore reported taking the $\Lambda\to\infty$ limit of the convergent terms (divergent pieces have to cancel).
Due to this procedure, the presented integrals of `cross-sections' can be negative when in the presence of boundary terms.  We stress this is just an artifact of the way we are presenting the results.

Another subtlety concerns the contributions of theory scenarios with heavy and light particles inside the loop.
In some cases, the couplings considered can also induce dimension five operators that can induce loop contributions to $c_1$ and need to be considered in the dispersion relation.
We did so by computing the soft region of each diagram (when necessary) and taking the first derivative with respect to $s$ (see Eq. \eqref{eq:cn_def}).
The results in this section are reported after applying this subtraction as well.

\subsection{Higgs couplings: Extensions with Vectors}
\label{app:vectors}

In this section, we report the contributions generated by the following couplings:
\begin{align}
    \mathcal{L}\supset&  \, T_{i s_i v_j} \phi^\dagger_i i\stackrel{\leftrightarrow}{\partial}_\mu \Phi_{s_i} V^\mu_{v_j} + \frac{1}{2}T^v_{i v_i v_j} \phi_i V_{\mu,v_i}V^\mu_{v_j} + \mathrm{h.c.}
\end{align}
The results proportional only to the trilinear $\phi-\Phi-V$ coupling, corresponding to diagrams in Fig.~\ref{fig:box-gauge-scalar}), are the following:
\begin{align}
\label{eqs:discbox-vector-scalar}
    A^{ij}=&\frac{31}{60 M^2}  (T^*_{i v_1}T_{j v_2})(T_{i v_1} T^*_{j v_2}) ,\qquad\, A^{i\bar{j}}=0,\\
    B^{ij}=&-\frac{52}{5 M^2}  (T^*_{i v_1}T_{i v_2})(T_{j v_1} T^*_{j v_2}) ,\qquad\, B^{i\bar{j}}=0,\qquad\, B^{\infty}=\frac{35}{3 M^2}  (T^*_{i v_1}T_{i v_2})(T_{j v_1} T^*_{j v_2})\nonumber\\
    C^{ij}=&\frac{53}{45 M^2}  (T^*_{i v_1}T_{j v_2})(T_{i v_2} T^*_{j v_1}) ,\qquad\, C^{i\bar{j}}=\frac{347}{180 M^2}  (T^*_{i v_1}T_{j v_2})(T_{i v_2} T^*_{j v_1}),\nonumber\\
    D^{ij}=&0 ,\qquad\, D^{i\bar{j}}=-\frac{52}{5 M^2}  (T^*_{i v_1}T_{i v_2})(T_{j v_2} T^*_{j v_1}),\qquad\, D^{\infty}= -\frac{35}{3 M^2}  T^*_{i v_1}T_{i v_2})(T_{j v_2} T^*_{j v_1})\nonumber\\
    E^{ij}=&0 ,\qquad\, E^{i\bar{j}}=\frac{31}{60 M^2}  (T^*_{i s_1}T_{i s_2})(T_{j s_2} T^*_{j s_1}),\nonumber\\
    F^{ij}=&\frac{347}{180 M^2}  (T^*_{i s_1}T_{j s_2})(T_{j s_1} T^*_{i s_2}) ,\qquad\, F^{i\bar{j}}=\frac{53}{45 M^2}  (T^*_{i s_1}T_{j s_2})(T^*_{j s_1} T_{i s_2}),\nonumber  
\end{align}

Regarding the contributions only proportional to the trilinear $\phi V^2$ coupling (depicted in Fig.~\ref{fig:all-boson-boxes}), the results are proportional to those in Eq. \eqref{eq:resultsdiagbox}, with a $d=4$ enhancement:
\begin{subequations}
\label{eq:resultsboxvbosons}
\begin{align}
    A^{ij}=& \frac{|\kappa|^4}{15 M^6} ((T^v_{i  v_1} T^{v*}_{i  v_2})( T^{v*}_{j  v_1} T^v_{j v_2} ) + (i\leftrightarrow j ))\,,\qquad A^{i\bar{j}}=0\,,\label{eq:Aij}\\
    B^{ij}=&0\,,\qquad B^{i\bar{j}} = \frac{|\kappa|^4}{15 M^6}(T^v_{i  v_1} T^{v*}_{i  v_2})( T^v_{j  v_1} T^{v*}_{j v_2} ) \,,\\
    C^{ij} =&\, C^{i\bar{j}} = \frac{4|\kappa|^4}{45 M^6}(T^v_{iv_1}T^{v*}_{jv_2})(T^{v*}_{i v_2}T^{v}_{j v_1})\,,
\end{align}
\end{subequations}

Finally, we present the mixed $T^v T$ contributions from Fig. \ref{fig:all-box-3boson-1scalar-reordered}:
\begin{align}
    A_{1+2}^{ij}&=\frac{3}{20 M^4} 2\mathrm{Re}\big(T^*_{is_1}T^{v*}_{i}T^v_j T_{j s_1}\big),\qquad\, A_{1+2}^{i\bar{j}}=0,\nonumber\\
    B_{1+2}^{ij}&=-\frac{7}{120 M^4} 2\mathrm{Re}\big(T^*_{is_1}T^{v*}_{j}T^v_j T_{i s_1}\big),\qquad\, B_{1+2}^{i\bar{j}}=0,\nonumber\\
    C_{1+2}^{ij}&=\frac{41}{360 M^4} 2\mathrm{Re}\big(T^*_{is_1}T^{v}_{j}T^{v*}_i T_{j s_1}\big),\qquad\, C_{1+2}^{i\bar{j}}=-\frac{17}{180 M^4} 2\mathrm{Re}\big(T^*_{is_1}T^{v}_{j}T^{v*}_i T_{j s_1}\big),\nonumber\\
    D_{1+2}^{ij}&=0,\qquad\, D_{1+2}^{i\bar{j}}=-\frac{7}{120 M^4} 2\mathrm{Re}\big(T^*_{is_1}T^{v}_{j}T^{v*}_j T_{i s_1}\big),\nonumber\\
    C_{3+4}^{ij}&=+\frac{17}{180 M^4} \big(T_{js_1}T^{v}_{i}T^{v}_j T_{i s_1} + T^*_{is_1}T^{v*}_{j}T^{v*}_i T^*_{j s_1}\big),\nonumber\\
    C_{3+4}^{i\bar{j}}&=-\frac{41}{360 M^4} \big(T_{js_1}T^{v}_{i}T^{v}_j T_{i s_1} + T^*_{is_1}T^{v*}_{j}T^{v*}_i T^*_{j s_1}\big),\nonumber\\
    D_{3+4}^{ij}&=-\frac{3}{20 M^4} 2\mathrm{Re}\big(T_{is_1}T^{v}_{i}T^{v}_j T_{j s_1}\big),\qquad\, D_{3+4}^{i\bar{j}}=0,
    \label{eq:mixed_TvT}
\end{align}

We can see from these results that no size comparison can be inferred from the different group theory factors. Therefore, the sign of the result proportional to this combination is not fixed in general. However, in the case of having only $A_{1,2}, B_{1,2}$ the contribution can be rearranged into a positive combination when taking into account the diagrams proportional to $(T^v)^4$ and $T^4$.

\usetikzlibrary{arrows.meta, decorations.markings, decorations.pathmorphing, calc}

\begin{figure}[p]
\centering
\tikzset{
  avvtx/.style={circle, fill=black, inner sep=1.5pt},
  avleg/.style={dashed, thick, postaction={decorate},
    decoration={markings, mark=at position #1 with {\arrow{Stealth}}}},
  avside/.style={thick, decorate,
    decoration={snake, amplitude=0.8mm, segment length=2.38mm, pre length=0mm, post length=0mm}},
  avdiag/.style={thick, decorate,
    decoration={snake, amplitude=0.8mm, segment length=2.53mm, pre length=0mm, post length=0mm}},
}

\begin{subfigure}[b]{0.31\textwidth}
\centering
\begin{tikzpicture}[scale=0.55]
  \coordinate (A) at (-1.3, 1.3); 
  \coordinate (B) at ( 1.3, 1.3); 
  \coordinate (C) at ( 1.3,-1.3); 
  \coordinate (D) at (-1.3,-1.3); 
  \draw[avside] (A) -- (B);
  \draw[avside] (B) -- (C);
  \draw[avside] (C) -- (D);
  \draw[avside] (D) -- (A);
  \draw[avleg=0.55] (-2.4, 2.4) -- (A);
  \draw[avleg=0.45] (D) -- (-2.4,-2.4);
  \draw[avleg=0.55] (B) -- ( 2.4, 2.4);
  \draw[avleg=0.45] ( 2.4,-2.4) -- (C);
  \foreach \p in {A,B,C,D} \node[avvtx] at (\p) {};
  \node[anchor=south east, inner sep=1.5pt] at (-2.4, 2.4) {$H$};
  \node[anchor=north east, inner sep=1.5pt] at (-2.4,-2.4) {$H^{\dagger}$};
  \node[anchor=south west, inner sep=1.5pt] at ( 2.4, 2.4) {$H$};
  \node[anchor=north west, inner sep=1.5pt] at ( 2.4,-2.4) {$H^{\dagger}$};
\end{tikzpicture}
\caption{}
\end{subfigure}
\hfill
\begin{subfigure}[b]{0.31\textwidth}
\centering
\begin{tikzpicture}[scale=0.55]
  \coordinate (A) at (-1.3, 1.3); 
  \coordinate (B) at ( 1.3, 1.3); 
  \coordinate (C) at ( 1.3,-1.3); 
  \coordinate (D) at (-1.3,-1.3); 
  \draw[avside] (A) -- (B);
  \draw[avside] (C) -- (D);
  \draw[avdiag] (A) -- (C);
  \draw[white, line width=6pt] ($(B)!0.4!(D)$) -- ($(B)!0.6!(D)$); 
  \draw[avdiag] (B) -- (D);
  \draw[avleg=0.55] (-2.4, 2.4) -- (A);
  \draw[avleg=0.45] (D) -- (-2.4,-2.4);
  \draw[avleg=0.55] (B) -- ( 2.4, 2.4);
  \draw[avleg=0.45] ( 2.4,-2.4) -- (C);
  \foreach \p in {A,B,C,D} \node[avvtx] at (\p) {};
  \node[anchor=south east, inner sep=1.5pt] at (-2.4, 2.4) {$H$};
  \node[anchor=north east, inner sep=1.5pt] at (-2.4,-2.4) {$H^{\dagger}$};
  \node[anchor=south west, inner sep=1.5pt] at ( 2.4, 2.4) {$H$};
  \node[anchor=north west, inner sep=1.5pt] at ( 2.4,-2.4) {$H^{\dagger}$};
\end{tikzpicture}
\caption{}
\end{subfigure}
\hfill
\begin{subfigure}[b]{0.31\textwidth}
\centering
\begin{tikzpicture}[scale=0.55]
  \coordinate (A) at (-1.3, 1.3); 
  \coordinate (B) at ( 1.3, 1.3); 
  \coordinate (C) at ( 1.3,-1.3); 
  \coordinate (D) at (-1.3,-1.3); 
  \draw[avside] (A) -- (D);
  \draw[avside] (B) -- (C);
  \draw[avdiag] (A) -- (C);
  \draw[white, line width=6pt] ($(B)!0.4!(D)$) -- ($(B)!0.6!(D)$); 
  \draw[avdiag] (B) -- (D);
  \draw[avleg=0.55] (-2.4, 2.4) -- (A);
  \draw[avleg=0.45] (D) -- (-2.4,-2.4);
  \draw[avleg=0.55] (B) -- ( 2.4, 2.4);
  \draw[avleg=0.45] ( 2.4,-2.4) -- (C);
  \foreach \p in {A,B,C,D} \node[avvtx] at (\p) {};
  \node[anchor=south east, inner sep=1.5pt] at (-2.4, 2.4) {$H$};
  \node[anchor=north east, inner sep=1.5pt] at (-2.4,-2.4) {$H^{\dagger}$};
  \node[anchor=south west, inner sep=1.5pt] at ( 2.4, 2.4) {$H$};
  \node[anchor=north west, inner sep=1.5pt] at ( 2.4,-2.4) {$H^{\dagger}$};
\end{tikzpicture}
\caption{}
\end{subfigure}

\caption{Box topologies contributing to $HH^\dagger$ scattering only with heavy vector bosons inside the loop. See Eq.~\eqref{eq:resultsboxvbosons} for the results of each discontinuity.}
\label{fig:all-boson-boxes}
\end{figure}
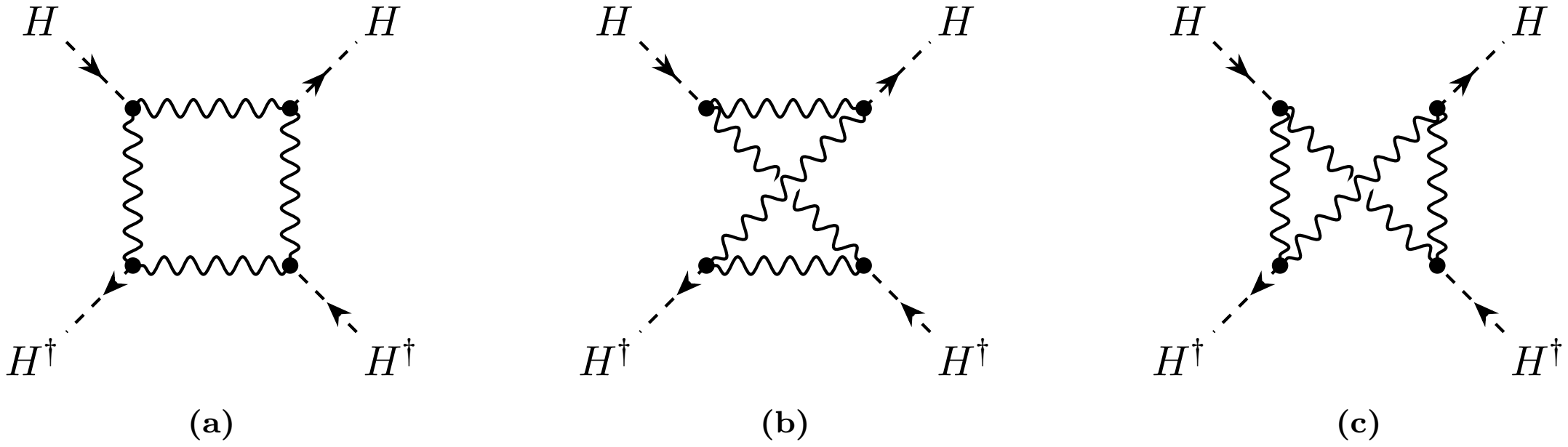

\usetikzlibrary{arrows.meta, decorations.markings, decorations.pathmorphing, calc}

\begin{figure}[p]
\centering
\tikzset{
  svvtx/.style={circle, fill=black, inner sep=1.4pt},
  svleg/.style={dashed, thick, postaction={decorate},
    decoration={markings, mark=at position #1 with {\arrow{Stealth}}}},
  svside/.style={thick, decorate,
    decoration={snake, amplitude=0.75mm, segment length=2.17mm, pre length=0mm, post length=0mm}},
  svdiag/.style={thick, decorate,
    decoration={snake, amplitude=0.75mm, segment length=2.30mm, pre length=0mm, post length=0mm}},
  svscalar/.style={dashed, double, thick, double distance=1.3pt},
}

\begin{subfigure}[b]{0.23\textwidth}
\centering
\begin{tikzpicture}[scale=0.5]
  \coordinate (A) at (-1.3, 1.3); 
  \coordinate (B) at ( 1.3, 1.3); 
  \coordinate (C) at ( 1.3,-1.3); 
  \coordinate (D) at (-1.3,-1.3); 
  \draw[svside] (A) -- (B);
  \draw[svside] (B) -- (C);
  \draw[svside] (C) -- (D);
  \draw[svscalar] (D) -- (A);
  \draw[svleg=0.55] (-2.4, 2.4) -- (A);
  \draw[svleg=0.45] (D) -- (-2.4,-2.4);
  \draw[svleg=0.55] (B) -- ( 2.4, 2.4);
  \draw[svleg=0.45] ( 2.4,-2.4) -- (C);
  \foreach \p in {A,B,C,D} \node[svvtx] at (\p) {};
  \node[anchor=south east, inner sep=1.5pt] at (-2.4, 2.4) {$H$};
  \node[anchor=north east, inner sep=1.5pt] at (-2.4,-2.4) {$H^{\dagger}$};
  \node[anchor=south west, inner sep=1.5pt] at ( 2.4, 2.4) {$H$};
  \node[anchor=north west, inner sep=1.5pt] at ( 2.4,-2.4) {$H^{\dagger}$};
\end{tikzpicture}
\caption*{A1}
\end{subfigure}
\hfill
\begin{subfigure}[b]{0.23\textwidth}
\centering
\begin{tikzpicture}[scale=0.5]
  \coordinate (A) at (-1.3, 1.3); 
  \coordinate (B) at ( 1.3, 1.3); 
  \coordinate (C) at ( 1.3,-1.3); 
  \coordinate (D) at (-1.3,-1.3); 
  \draw[svside] (A) -- (B);
  \draw[svscalar] (B) -- (C);
  \draw[svside] (C) -- (D);
  \draw[svside] (D) -- (A);
  \draw[svleg=0.55] (-2.4, 2.4) -- (A);
  \draw[svleg=0.45] (D) -- (-2.4,-2.4);
  \draw[svleg=0.55] (B) -- ( 2.4, 2.4);
  \draw[svleg=0.45] ( 2.4,-2.4) -- (C);
  \foreach \p in {A,B,C,D} \node[svvtx] at (\p) {};
  \node[anchor=south east, inner sep=1.5pt] at (-2.4, 2.4) {$H$};
  \node[anchor=north east, inner sep=1.5pt] at (-2.4,-2.4) {$H^{\dagger}$};
  \node[anchor=south west, inner sep=1.5pt] at ( 2.4, 2.4) {$H$};
  \node[anchor=north west, inner sep=1.5pt] at ( 2.4,-2.4) {$H^{\dagger}$};
\end{tikzpicture}
\caption*{A2}
\end{subfigure}
\hfill
\begin{subfigure}[b]{0.23\textwidth}
\centering
\begin{tikzpicture}[scale=0.5]
  \coordinate (A) at (-1.3, 1.3); 
  \coordinate (B) at ( 1.3, 1.3); 
  \coordinate (C) at ( 1.3,-1.3); 
  \coordinate (D) at (-1.3,-1.3); 
  \draw[svscalar] (A) -- (B);
  \draw[svside] (B) -- (C);
  \draw[svside] (C) -- (D);
  \draw[svside] (D) -- (A);
  \draw[svleg=0.55] (-2.4, 2.4) -- (A);
  \draw[svleg=0.45] (D) -- (-2.4,-2.4);
  \draw[svleg=0.55] (B) -- ( 2.4, 2.4);
  \draw[svleg=0.45] ( 2.4,-2.4) -- (C);
  \foreach \p in {A,B,C,D} \node[svvtx] at (\p) {};
  \node[anchor=south east, inner sep=1.5pt] at (-2.4, 2.4) {$H$};
  \node[anchor=north east, inner sep=1.5pt] at (-2.4,-2.4) {$H^{\dagger}$};
  \node[anchor=south west, inner sep=1.5pt] at ( 2.4, 2.4) {$H$};
  \node[anchor=north west, inner sep=1.5pt] at ( 2.4,-2.4) {$H^{\dagger}$};
\end{tikzpicture}
\caption*{B1}
\end{subfigure}
\hfill
\begin{subfigure}[b]{0.23\textwidth}
\centering
\begin{tikzpicture}[scale=0.5]
  \coordinate (A) at (-1.3, 1.3); 
  \coordinate (B) at ( 1.3, 1.3); 
  \coordinate (C) at ( 1.3,-1.3); 
  \coordinate (D) at (-1.3,-1.3); 
  \draw[svside] (A) -- (B);
  \draw[svside] (B) -- (C);
  \draw[svscalar] (C) -- (D);
  \draw[svside] (D) -- (A);
  \draw[svleg=0.55] (-2.4, 2.4) -- (A);
  \draw[svleg=0.45] (D) -- (-2.4,-2.4);
  \draw[svleg=0.55] (B) -- ( 2.4, 2.4);
  \draw[svleg=0.45] ( 2.4,-2.4) -- (C);
  \foreach \p in {A,B,C,D} \node[svvtx] at (\p) {};
  \node[anchor=south east, inner sep=1.5pt] at (-2.4, 2.4) {$H$};
  \node[anchor=north east, inner sep=1.5pt] at (-2.4,-2.4) {$H^{\dagger}$};
  \node[anchor=south west, inner sep=1.5pt] at ( 2.4, 2.4) {$H$};
  \node[anchor=north west, inner sep=1.5pt] at ( 2.4,-2.4) {$H^{\dagger}$};
\end{tikzpicture}
\caption*{B2}
\end{subfigure}

\vspace{1.2em}

\begin{subfigure}[b]{0.23\textwidth}
\centering
\begin{tikzpicture}[scale=0.5]
  \coordinate (A) at (-1.3, 1.3); 
  \coordinate (B) at ( 1.3, 1.3); 
  \coordinate (C) at ( 1.3,-1.3); 
  \coordinate (D) at (-1.3,-1.3); 
  \draw[svscalar] (A) -- (D);
  \draw[svside] (B) -- (C);
  \draw[svdiag] (A) -- (C);
  \draw[white, line width=6pt] ($(B)!0.4!(D)$) -- ($(B)!0.6!(D)$); 
  \draw[svdiag] (B) -- (D);
  \draw[svleg=0.55] (-2.4, 2.4) -- (A);
  \draw[svleg=0.45] (D) -- (-2.4,-2.4);
  \draw[svleg=0.55] (B) -- ( 2.4, 2.4);
  \draw[svleg=0.45] ( 2.4,-2.4) -- (C);
  \foreach \p in {A,B,C,D} \node[svvtx] at (\p) {};
  \node[anchor=south east, inner sep=1.5pt] at (-2.4, 2.4) {$H$};
  \node[anchor=north east, inner sep=1.5pt] at (-2.4,-2.4) {$H^{\dagger}$};
  \node[anchor=south west, inner sep=1.5pt] at ( 2.4, 2.4) {$H$};
  \node[anchor=north west, inner sep=1.5pt] at ( 2.4,-2.4) {$H^{\dagger}$};
\end{tikzpicture}
\caption*{C1}
\end{subfigure}
\hfill
\begin{subfigure}[b]{0.23\textwidth}
\centering
\begin{tikzpicture}[scale=0.5]
  \coordinate (A) at (-1.3, 1.3); 
  \coordinate (B) at ( 1.3, 1.3); 
  \coordinate (C) at ( 1.3,-1.3); 
  \coordinate (D) at (-1.3,-1.3); 
  \draw[svside] (A) -- (D);
  \draw[svscalar] (B) -- (C);
  \draw[svdiag] (A) -- (C);
  \draw[white, line width=6pt] ($(B)!0.4!(D)$) -- ($(B)!0.6!(D)$); 
  \draw[svdiag] (B) -- (D);
  \draw[svleg=0.55] (-2.4, 2.4) -- (A);
  \draw[svleg=0.45] (D) -- (-2.4,-2.4);
  \draw[svleg=0.55] (B) -- ( 2.4, 2.4);
  \draw[svleg=0.45] ( 2.4,-2.4) -- (C);
  \foreach \p in {A,B,C,D} \node[svvtx] at (\p) {};
  \node[anchor=south east, inner sep=1.5pt] at (-2.4, 2.4) {$H$};
  \node[anchor=north east, inner sep=1.5pt] at (-2.4,-2.4) {$H^{\dagger}$};
  \node[anchor=south west, inner sep=1.5pt] at ( 2.4, 2.4) {$H$};
  \node[anchor=north west, inner sep=1.5pt] at ( 2.4,-2.4) {$H^{\dagger}$};
\end{tikzpicture}
\caption*{C2}
\end{subfigure}
\hfill
\begin{subfigure}[b]{0.23\textwidth}
\centering
\begin{tikzpicture}[scale=0.5]
  \coordinate (A) at (-1.3, 1.3); 
  \coordinate (B) at ( 1.3, 1.3); 
  \coordinate (C) at ( 1.3,-1.3); 
  \coordinate (D) at (-1.3,-1.3); 
  \draw[svside] (A) -- (D);
  \draw[svside] (B) -- (C);
  \draw[svscalar] (A) -- (C);
  \draw[white, line width=6pt] ($(B)!0.4!(D)$) -- ($(B)!0.6!(D)$); 
  \draw[svdiag] (B) -- (D);
  \draw[svleg=0.55] (-2.4, 2.4) -- (A);
  \draw[svleg=0.45] (D) -- (-2.4,-2.4);
  \draw[svleg=0.55] (B) -- ( 2.4, 2.4);
  \draw[svleg=0.45] ( 2.4,-2.4) -- (C);
  \foreach \p in {A,B,C,D} \node[svvtx] at (\p) {};
  \node[anchor=south east, inner sep=1.5pt] at (-2.4, 2.4) {$H$};
  \node[anchor=north east, inner sep=1.5pt] at (-2.4,-2.4) {$H^{\dagger}$};
  \node[anchor=south west, inner sep=1.5pt] at ( 2.4, 2.4) {$H$};
  \node[anchor=north west, inner sep=1.5pt] at ( 2.4,-2.4) {$H^{\dagger}$};
\end{tikzpicture}
\caption*{C3}
\end{subfigure}
\hfill
\begin{subfigure}[b]{0.23\textwidth}
\centering
\begin{tikzpicture}[scale=0.5]
  \coordinate (A) at (-1.3, 1.3); 
  \coordinate (B) at ( 1.3, 1.3); 
  \coordinate (C) at ( 1.3,-1.3); 
  \coordinate (D) at (-1.3,-1.3); 
  \draw[svside] (A) -- (D);
  \draw[svside] (B) -- (C);
  \draw[svdiag] (A) -- (C);
  \draw[white, line width=6pt] ($(B)!0.4!(D)$) -- ($(B)!0.6!(D)$); 
  \draw[svscalar] (B) -- (D);
  \draw[svleg=0.55] (-2.4, 2.4) -- (A);
  \draw[svleg=0.45] (D) -- (-2.4,-2.4);
  \draw[svleg=0.55] (B) -- ( 2.4, 2.4);
  \draw[svleg=0.45] ( 2.4,-2.4) -- (C);
  \foreach \p in {A,B,C,D} \node[svvtx] at (\p) {};
  \node[anchor=south east, inner sep=1.5pt] at (-2.4, 2.4) {$H$};
  \node[anchor=north east, inner sep=1.5pt] at (-2.4,-2.4) {$H^{\dagger}$};
  \node[anchor=south west, inner sep=1.5pt] at ( 2.4, 2.4) {$H$};
  \node[anchor=north west, inner sep=1.5pt] at ( 2.4,-2.4) {$H^{\dagger}$};
\end{tikzpicture}
\caption*{C4}
\end{subfigure}

\vspace{1.2em}

\begin{subfigure}[b]{0.23\textwidth}
\centering
\begin{tikzpicture}[scale=0.5]
  \coordinate (A) at (-1.3, 1.3); 
  \coordinate (B) at ( 1.3, 1.3); 
  \coordinate (C) at ( 1.3,-1.3); 
  \coordinate (D) at (-1.3,-1.3); 
  \draw[svscalar] (A) -- (B);
  \draw[svside] (C) -- (D);
  \draw[svdiag] (A) -- (C);
  \draw[white, line width=6pt] ($(B)!0.4!(D)$) -- ($(B)!0.6!(D)$); 
  \draw[svdiag] (B) -- (D);
  \draw[svleg=0.55] (-2.4, 2.4) -- (A);
  \draw[svleg=0.45] (D) -- (-2.4,-2.4);
  \draw[svleg=0.55] (B) -- ( 2.4, 2.4);
  \draw[svleg=0.45] ( 2.4,-2.4) -- (C);
  \foreach \p in {A,B,C,D} \node[svvtx] at (\p) {};
  \node[anchor=south east, inner sep=1.5pt] at (-2.4, 2.4) {$H$};
  \node[anchor=north east, inner sep=1.5pt] at (-2.4,-2.4) {$H^{\dagger}$};
  \node[anchor=south west, inner sep=1.5pt] at ( 2.4, 2.4) {$H$};
  \node[anchor=north west, inner sep=1.5pt] at ( 2.4,-2.4) {$H^{\dagger}$};
\end{tikzpicture}
\caption*{D1}
\end{subfigure}
\hfill
\begin{subfigure}[b]{0.23\textwidth}
\centering
\begin{tikzpicture}[scale=0.5]
  \coordinate (A) at (-1.3, 1.3); 
  \coordinate (B) at ( 1.3, 1.3); 
  \coordinate (C) at ( 1.3,-1.3); 
  \coordinate (D) at (-1.3,-1.3); 
  \draw[svside] (A) -- (B);
  \draw[svscalar] (C) -- (D);
  \draw[svdiag] (A) -- (C);
  \draw[white, line width=6pt] ($(B)!0.4!(D)$) -- ($(B)!0.6!(D)$); 
  \draw[svdiag] (B) -- (D);
  \draw[svleg=0.55] (-2.4, 2.4) -- (A);
  \draw[svleg=0.45] (D) -- (-2.4,-2.4);
  \draw[svleg=0.55] (B) -- ( 2.4, 2.4);
  \draw[svleg=0.45] ( 2.4,-2.4) -- (C);
  \foreach \p in {A,B,C,D} \node[svvtx] at (\p) {};
  \node[anchor=south east, inner sep=1.5pt] at (-2.4, 2.4) {$H$};
  \node[anchor=north east, inner sep=1.5pt] at (-2.4,-2.4) {$H^{\dagger}$};
  \node[anchor=south west, inner sep=1.5pt] at ( 2.4, 2.4) {$H$};
  \node[anchor=north west, inner sep=1.5pt] at ( 2.4,-2.4) {$H^{\dagger}$};
\end{tikzpicture}
\caption*{D2}
\end{subfigure}
\hfill
\begin{subfigure}[b]{0.23\textwidth}
\centering
\begin{tikzpicture}[scale=0.5]
  \coordinate (A) at (-1.3, 1.3); 
  \coordinate (B) at ( 1.3, 1.3); 
  \coordinate (C) at ( 1.3,-1.3); 
  \coordinate (D) at (-1.3,-1.3); 
  \draw[svside] (A) -- (B);
  \draw[svside] (C) -- (D);
  \draw[svscalar] (A) -- (C);
  \draw[white, line width=6pt] ($(B)!0.4!(D)$) -- ($(B)!0.6!(D)$); 
  \draw[svdiag] (B) -- (D);
  \draw[svleg=0.55] (-2.4, 2.4) -- (A);
  \draw[svleg=0.45] (D) -- (-2.4,-2.4);
  \draw[svleg=0.55] (B) -- ( 2.4, 2.4);
  \draw[svleg=0.45] ( 2.4,-2.4) -- (C);
  \foreach \p in {A,B,C,D} \node[svvtx] at (\p) {};
  \node[anchor=south east, inner sep=1.5pt] at (-2.4, 2.4) {$H$};
  \node[anchor=north east, inner sep=1.5pt] at (-2.4,-2.4) {$H^{\dagger}$};
  \node[anchor=south west, inner sep=1.5pt] at ( 2.4, 2.4) {$H$};
  \node[anchor=north west, inner sep=1.5pt] at ( 2.4,-2.4) {$H^{\dagger}$};
\end{tikzpicture}
\caption*{D3}
\end{subfigure}
\hfill
\begin{subfigure}[b]{0.23\textwidth}
\centering
\begin{tikzpicture}[scale=0.5]
  \coordinate (A) at (-1.3, 1.3); 
  \coordinate (B) at ( 1.3, 1.3); 
  \coordinate (C) at ( 1.3,-1.3); 
  \coordinate (D) at (-1.3,-1.3); 
  \draw[svside] (A) -- (B);
  \draw[svside] (C) -- (D);
  \draw[svdiag] (A) -- (C);
  \draw[white, line width=6pt] ($(B)!0.4!(D)$) -- ($(B)!0.6!(D)$); 
  \draw[svscalar] (B) -- (D);
  \draw[svleg=0.55] (-2.4, 2.4) -- (A);
  \draw[svleg=0.45] (D) -- (-2.4,-2.4);
  \draw[svleg=0.55] (B) -- ( 2.4, 2.4);
  \draw[svleg=0.45] ( 2.4,-2.4) -- (C);
  \foreach \p in {A,B,C,D} \node[svvtx] at (\p) {};
  \node[anchor=south east, inner sep=1.5pt] at (-2.4, 2.4) {$H$};
  \node[anchor=north east, inner sep=1.5pt] at (-2.4,-2.4) {$H^{\dagger}$};
  \node[anchor=south west, inner sep=1.5pt] at ( 2.4, 2.4) {$H$};
  \node[anchor=north west, inner sep=1.5pt] at ( 2.4,-2.4) {$H^{\dagger}$};
\end{tikzpicture}
\caption*{D4}
\end{subfigure}

\caption{Box topologies contributing to $HH^\dagger$ scattering with scalar and vector bosons inside the loop. See Eq.~\eqref{eq:mixed_TvT} for the discontinuities of each diagram.}
\label{fig:all-box-3boson-1scalar-reordered}
\end{figure}
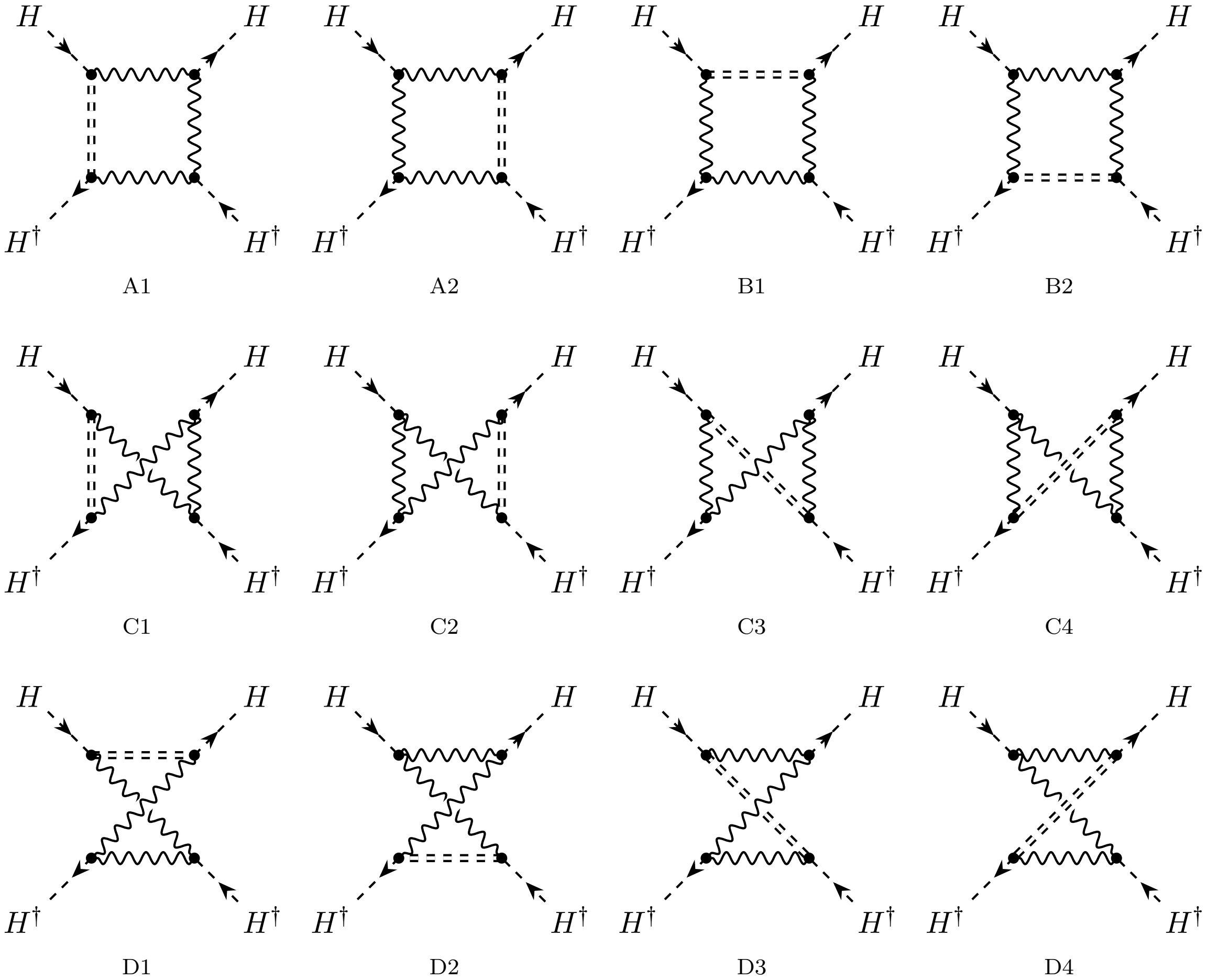

\subsection{4-fermion operators: Scalar extensions}
\label{app:4fermions}
We present here the results proportional to the following coupling:
\begin{equation}
    \mathcal{L}\supset T_{i f_i s_j} \overline{\psi}_{i} \Psi_{f_i} S_{s_j} + \mathrm{h.c.},
\end{equation}
with $\psi$ being the light fermion and $\Psi, S$ being heavy or light. All the possible topologies are included in Fig.~\ref{fig:box-diagrams}. If both $\Psi$ and $S$ are heavy, we obtain:
\begin{align}
\label{eq:disc4fermions}
    A^{ij}=&\frac{1}{6 M^2}  (T^*_{i f_1}T_{i f_2})(T_{j f_1} T^*_{j f_2}) ,\qquad\, A^{i\bar{j}}=0, \\
    B^{ij}=&\frac{1}{6 M^2}(T^*_{i f_1}T_{j f_2})(T_{i f_1} T^*_{j f_2})   ,\qquad\, B^{i\bar{j}}=0,\nonumber\\
    C^{ij}=&0 ,\qquad\, C^{i\bar{j}}=\frac{1}{6 M^2}  (T^*_{j f_1}T_{j f_2})(T_{i f_1} T^*_{i f_2}),\nonumber\\
    D^{ij}=&-\frac{1}{12 M^2} (T^*_{j f_1}T_{i f_2})(T_{j f_2} T^*_{i f_1}) ,\qquad\, D^{i\bar{j}}=\frac{1}{12 M^2}  (T^*_{i f_1}T_{i f_2})(T_{j f_2} T^*_{j f_1}),\nonumber\\
    E^{ij}=&0 ,\qquad\, E^{i\bar{j}}=\frac{1}{6 M^2}  (T^*_{i s_1}T_{i s_2})(T_{j s_2} T^*_{j s_1}),\nonumber\\
    F^{ij}=&-\frac{1}{12 M^2}  (T_{i s_1} T^*_{j s_2})(T_{j s_1} T^*_{i s_2}) ,\qquad\, F^{i\bar{j}}=\frac{1}{12 M^2}  (T_{i s_1} T^*_{j s_2})(T_{j s_1} T^*_{i s_2}),\nonumber  
\end{align}

If $\Psi$ is heavy but $S$ is a light scalar, we instead obtain:
\begin{align}
    \label{eq:appheavyfermionlightscalar}
    A^{ij}=&\frac{1}{2 M^2}  (T^*_{i f_1}T_{i f_2})(T_{j f_1} T^*_{j f_2}) ,\qquad\, A^{i\bar{j}}=0, \\
    B^{ij}=&\frac{1}{2 M^2}(T^*_{i f_1}T_{j f_2})(T_{i f_1} T^*_{j f_2})   ,\qquad\, B^{i\bar{j}}=0,\nonumber\\
    C^{ij}=&0 ,\qquad\, C^{i\bar{j}}=-\frac{1}{ M^2}\bigg(2-\log(\frac{M^2}{\mu^2})\bigg)  (T^*_{j f_1}T_{j f_2})(T_{i f_1} T^*_{i f_2}),\nonumber\\
    D^{ij}=&\frac{1}{M^2} (T^*_{j f_1}T_{i f_2})(T_{j f_2} T^*_{i f_1}) ,\qquad\, D^{i\bar{j}}=-\frac{1}{ M^2}\bigg(1-\log(\frac{M^2}{\mu^2})\bigg)(T^*_{i f_1}T_{i f_2})(T_{j f_2} T^*_{j f_1}),\nonumber\\
    E^{ij}=&0 ,\qquad\, E^{i\bar{j}}=\frac{1}{2 M^2}  (T^*_{i s_1}T_{i s_2})(T_{j s_2} T^*_{j s_1}),\nonumber\\
    F^{ij}=&\frac{1}{4 M^2}  (T_{i s_1} T^*_{j s_2})(T_{j s_1} T^*_{i s_2}) ,\qquad\, F^{i\bar{j}}=\frac{3}{4 M^2}  (T_{i s_1} T^*_{j s_2})(T_{j s_1} T^*_{i s_2}),\nonumber  
\end{align}

Conversely, if $S$ is a heavy scalar but $\Psi$ is a light fermion:
\begin{align}
    A^{ij}=&\frac{1}{2 M^2}  (T^*_{i f_1}T_{i f_2})(T_{j f_1} T^*_{j f_2}) ,\qquad\, A^{i\bar{j}}=0, \\
    B^{ij}=&\frac{1}{2 M^2}(T^*_{i f_1}T_{j f_2})(T_{i f_1} T^*_{j f_2})   ,\qquad\, B^{i\bar{j}}=0,\nonumber\\
    C^{ij}=& C^{i\bar{j}}=0,\nonumber\\
    D^{ij}=& D^{i\bar{j}}=0,\nonumber\\
    E^{ij}=&0 ,\qquad\, E^{i\bar{j}}=\frac{1}{2 M^2}  (T^*_{i s_1}T_{i s_2})(T_{j s_2} T^*_{j s_1}),\nonumber\\
    F^{ij}=&-\frac{3}{4 M^2}  (T_{i s_1} T^*_{j s_2})(T_{j s_1} T^*_{i s_2}) ,\qquad\, F^{i\bar{j}}=-\frac{1}{4 M^2}  (T_{i s_1} T^*_{j s_2})(T_{j s_1} T^*_{i s_2}),\nonumber   
\end{align}

\subsection{4-fermion operators: Vector extensions}
\label{app:4fermionsvectors}
In extensions including a heavy vector $V_\mu$, we define the following coupling with the light fermion $\psi$:
\begin{equation}
\label{eq:lagvecfermion}
    \mathcal{L}\supset T_{i f_i v_j} \overline{\psi}_{i} \gamma_\mu \Psi_{f_i} V^\mu_{v_j} + \mathrm{h.c.}
\end{equation}
The possible topologies are depicted in Fig.~\ref{fig:box-diagrams}. If $\Psi$ is a heavy fermion, the results read:
\begin{align}
    A^{ij}=&-\frac{34}{3 M^2}  (T^*_{i f_1}T_{j f_2})(T_{i f_1} T^*_{j f_2}) ,\qquad\, A^{i\bar{j}}=0,\qquad A^\infty = \frac{12}{M^2}  (T^*_{i f_1}T_{j f_2})(T_{i f_1} T^*_{j f_2}) \nonumber\\
    B^{ij}=&\frac{2}{3 M^2}  (T^*_{i f_1}T_{i f_2})(T_{j f_1} T^*_{j f_2}) ,\qquad\, B^{i\bar{j}}=0,\nonumber\\
    C^{ij}=&-\frac{1}{3 M^2}  (T^*_{i f_1}T_{j f_2})(T_{i f_2} T^*_{j f_1}) ,\qquad\, C^{i\bar{j}}=\frac{1}{3 M^2}  (T^*_{i f_1}T_{j f_2})(T_{i f_2} T^*_{j f_1}),\nonumber\\
    D^{ij}=&0 ,\qquad\, D^{i\bar{j}}=\frac{2}{3 M^2}  (T^*_{i f_1}T_{i f_2})(T_{j f_2} T^*_{j f_1}),\nonumber\\
    E^{ij}=&0 ,\qquad\, E^{i\bar{j}}=-\frac{28}{3 M^2}  (T^*_{i v_1}T_{i v_2})(T_{j v_2} T^*_{j v_1}),\qquad\,E^\infty=-\frac{12}{ M^2}  (T^*_{i v_1}T_{i v_2})(T_{j v_2} T^*_{j v_1})\nonumber\\
    F^{ij}=&\frac{2}{3 M^2}  (T^*_{i v_1}T_{j v_2})(T_{j v_1} T^*_{i v_2}) ,\qquad\, F^{i\bar{j}}=\frac{10}{3 M^2}  (T^*_{i v_1}T_{j v_2})(T^*_{j v_1} T_{i v_2}),\nonumber  
\end{align}

Instead, if $\Psi$ is a light fermion:
\begin{align}
    A^{ij}=&-\frac{6}{M^2}  (T^*_{i f_1}T_{j f_2})(T_{i f_1} T^*_{j f_2}) ,\qquad\, A^{i\bar{j}}=0,\qquad A^\infty = \frac{8}{M^2}  (T^*_{i f_1}T_{j f_2})(T_{i f_1} T^*_{j f_2}) \nonumber\\
    B^{ij}=&\frac{2}{M^2}  (T^*_{i f_1}T_{i f_2})(T_{j f_1} T^*_{j f_2}) ,\qquad\, B^{i\bar{j}}=0,\nonumber\\
    C^{ij}=& C^{i\bar{j}}=0,\nonumber\\
    D^{ij}=& D^{i\bar{j}}=0,\nonumber\\
    E^{ij}=& E^{i\bar{j}}=0,\qquad\,E^\infty=-\frac{8}{ M^2}  (T^*_{i v_1}T_{i v_2})(T_{j v_2} T^*_{j v_1})\nonumber\\
    F^{ij}=&-\frac{8}{M^2}  (T^*_{i v_1}T_{j v_2})(T_{j v_1} T^*_{i v_2}) ,\qquad\, F^{i\bar{j}}=0, 
    \label{eq:vectorlightfermion}
\end{align}

\subsection{4-fermion operators: Vectors \& Scalars}
\label{app:4fermionvectorscalar}
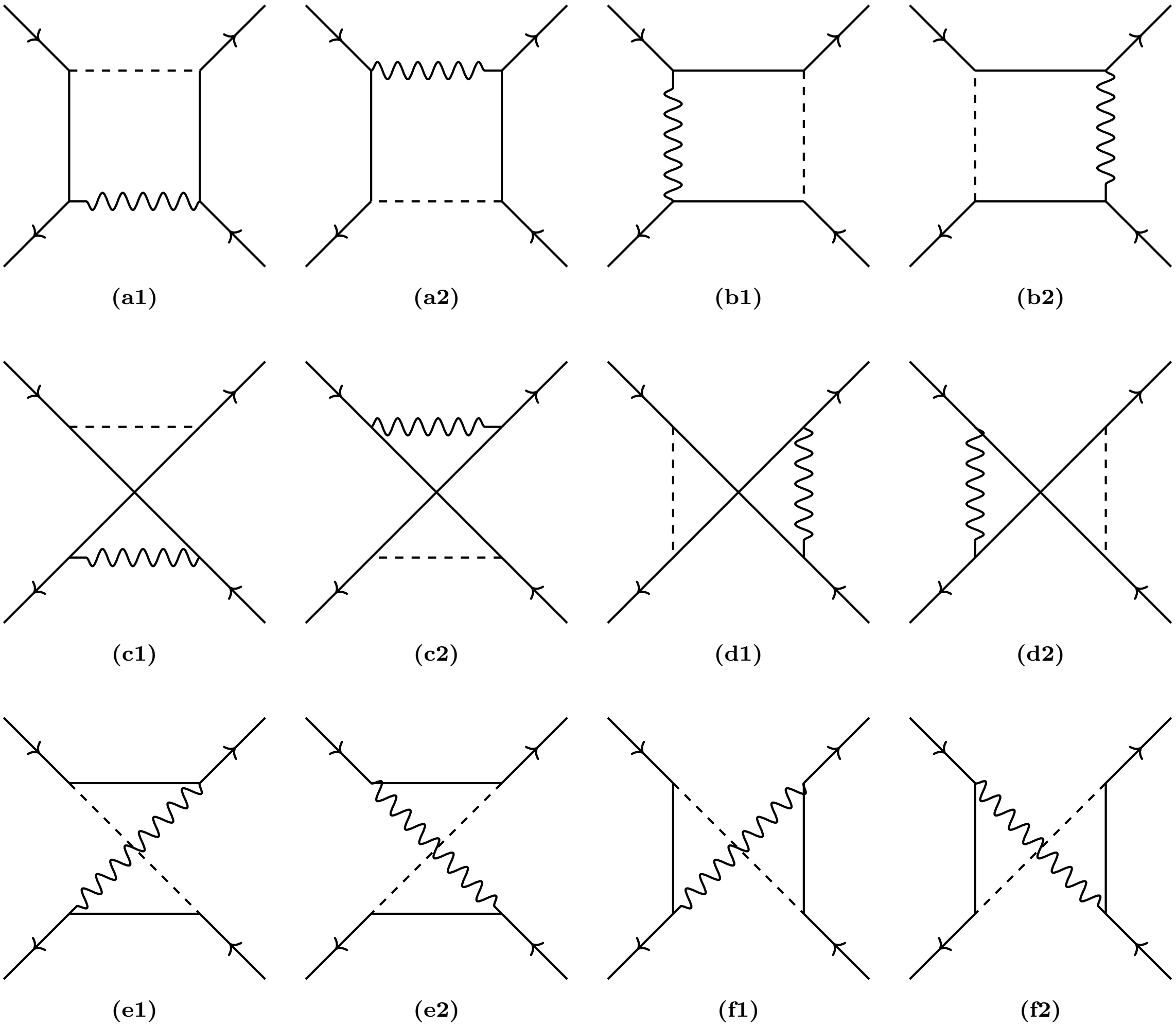
\begin{figure}[htbp]
  \centering

  \newcommand{\boxlegs}{
    \coordinate (v1) at (-1.2,  1.2);
    \coordinate (v2) at ( 1.2,  1.2);
    \coordinate (v3) at ( 1.2, -1.2);
    \coordinate (v4) at (-1.2, -1.2);
    \draw[fermion] (-2.4,  2.4) -- (v1);
    \draw[fermion] (v2) -- ( 2.4,  2.4);
    \draw[fermion] (v4) -- (-2.4, -2.4);
    \draw[fermion] ( 2.4, -2.4) -- (v3);
  }

  \begin{subfigure}[b]{0.23\textwidth}
    \centering
    \renewcommand{\thesubfigure}{a1}
    \begin{tikzpicture}[scale=0.7]
      \boxlegs
      \draw[scalar]  (v1) -- (v2);
      \draw[thick] (v2) -- (v3);
      \draw[boson]   (v3) -- (v4);
      \draw[thick] (v1) -- (v4);
    \end{tikzpicture}
    \caption{}
    \label{fig:diag-a1}
  \end{subfigure}
  \hfill  
  \begin{subfigure}[b]{0.23\textwidth}
    \centering
    \renewcommand{\thesubfigure}{a2}
    \begin{tikzpicture}[scale=0.7]
      \boxlegs
      \draw[boson]   (v1) -- (v2);
      \draw[thick] (v2) -- (v3);
      \draw[scalar]  (v3) -- (v4);
      \draw[thick] (v1) -- (v4);
    \end{tikzpicture}
    \caption{}
    \label{fig:diag-a2}
  \end{subfigure}
  \hfill  
  \begin{subfigure}[b]{0.23\textwidth}
    \centering
    \renewcommand{\thesubfigure}{b1}
    \begin{tikzpicture}[scale=0.7]
      \boxlegs
      \draw[thick] (v1) -- (v2);
      \draw[scalar]  (v2) -- (v3);
      \draw[thick] (v3) -- (v4);
      \draw[boson]   (v4) -- (v1);
    \end{tikzpicture}
    \caption{}
    \label{fig:diag-b1}
  \end{subfigure}
  \hfill  
  \begin{subfigure}[b]{0.23\textwidth}
    \centering
    \renewcommand{\thesubfigure}{b2}
    \begin{tikzpicture}[scale=0.7]
      \boxlegs
      \draw[thick] (v1) -- (v2);
      \draw[boson]   (v2) -- (v3);
      \draw[thick] (v3) -- (v4);
      \draw[scalar]  (v4) -- (v1);
    \end{tikzpicture}
    \caption{}
    \label{fig:diag-b2}
  \end{subfigure}

  \vspace{1.5em}

  \begin{subfigure}[b]{0.23\textwidth}
    \centering
    \renewcommand{\thesubfigure}{c1}
    \begin{tikzpicture}[scale=0.7]
      \boxlegs
      \draw[scalar]         (v1) -- (v2);
      \draw[boson]          (v3) -- (v4);
      \draw[thick] (v1) -- (v3);
      \draw[thick] (v2) -- (v4);
    \end{tikzpicture}
    \caption{}
    \label{fig:diag-c1}
  \end{subfigure}
  \hfill 
  \begin{subfigure}[b]{0.23\textwidth}
    \centering
    \renewcommand{\thesubfigure}{c2}
    \begin{tikzpicture}[scale=0.7]
      \boxlegs
      \draw[boson]          (v1) -- (v2);
      \draw[scalar]         (v3) -- (v4);
      \draw[thick] (v1) -- (v3);
      \draw[thick] (v2) -- (v4);
    \end{tikzpicture}
    \caption{}
    \label{fig:diag-c2}
  \end{subfigure}
  \hfill
  \begin{subfigure}[b]{0.23\textwidth}
    \centering
    \renewcommand{\thesubfigure}{d1}
    \begin{tikzpicture}[scale=0.7]
      \boxlegs
      \draw[scalar]         (v1) -- (v4);
      \draw[boson]          (v2) -- (v3);
      \draw[thick] (v1) -- (v3);
      \draw[thick] (v2) -- (v4);
    \end{tikzpicture}
    \caption{}
    \label{fig:diag-d1}
  \end{subfigure}
  \hfill  
  \begin{subfigure}[b]{0.23\textwidth}
    \centering
    \renewcommand{\thesubfigure}{d2}
    \begin{tikzpicture}[scale=0.7]
      \boxlegs
      \draw[boson]          (v1) -- (v4);
      \draw[scalar]         (v2) -- (v3);
      \draw[thick] (v1) -- (v3);
      \draw[thick] (v2) -- (v4);
    \end{tikzpicture}
    \caption{}
    \label{fig:diag-d2}
  \end{subfigure}

  \vspace{1.5em}

  \begin{subfigure}[b]{0.23\textwidth}
    \centering
    \renewcommand{\thesubfigure}{e1}
    \begin{tikzpicture}[scale=0.7]
      \boxlegs
      \draw[thick] (v1) -- (v2);
      \draw[thick] (v3) -- (v4);
      \draw[scalar]  (v1) -- (v3);
      \draw[boson]   (v2) -- (v4);
    \end{tikzpicture}
    \caption{}
    \label{fig:diag-e1}
  \end{subfigure}
  \hfill  
  \begin{subfigure}[b]{0.23\textwidth}
    \centering
    \renewcommand{\thesubfigure}{e2}
    \begin{tikzpicture}[scale=0.7]
      \boxlegs
      \draw[thick] (v1) -- (v2);
      \draw[thick] (v3) -- (v4);
      \draw[boson]   (v1) -- (v3);
      \draw[scalar]  (v2) -- (v4);
    \end{tikzpicture}
    \caption{}
    \label{fig:diag-e2}
  \end{subfigure}
  \hfill  
  \begin{subfigure}[b]{0.23\textwidth}
    \centering
    \renewcommand{\thesubfigure}{f1}
    \begin{tikzpicture}[scale=0.7]
      \boxlegs
      \draw[thick] (v1) -- (v4);
      \draw[thick] (v2) -- (v3);
      \draw[scalar]  (v1) -- (v3);
      \draw[boson]   (v2) -- (v4);
    \end{tikzpicture}
    \caption{}
    \label{fig:diag-f1}
  \end{subfigure}
  \hfill 
  \begin{subfigure}[b]{0.23\textwidth}
    \centering
    \renewcommand{\thesubfigure}{f2}
    \begin{tikzpicture}[scale=0.7]
      \boxlegs
      \draw[thick] (v1) -- (v4);
      \draw[thick] (v2) -- (v3);
      \draw[boson]   (v1) -- (v3);
      \draw[scalar]  (v2) -- (v4);
    \end{tikzpicture}
    \caption{}
    \label{fig:diag-f2}
  \end{subfigure}

  \caption{One-loop diagrams contributing to 4-fermion scattering with internal fermions, scalars and vectors. See Eq.~\eqref{eq:4ferm_TvTs} for the discontinuities of each diagram.}
  \label{fig:box-diagrams-mixed-vector-scalars}
\end{figure}

Finally, we consider the contributions simultaneously proportional to the following couplings between a heavy fermion $\Psi$, vector $V$ and scalar $S$:
\begin{equation}
    \mathcal{L}\supset T^v_{i f_i v_j} \overline{\psi}_{i} \gamma_\mu \Psi_{f_i} V^\mu_{v_j} +T^{s}_{i f_i s_j} \overline{\psi}_{i} \Psi_{f_i} S_{s_j} + \mathrm{h.c.}
\end{equation}
All the possible diagrams are included in Fig.~\ref{fig:box-diagrams-mixed-vector-scalars}:
\begin{align}
    A^{ij}_{1+2}=&\frac{1}{3 M^2} (T^{v*}_{i f_1}T^v_{if_2})(T^s_{jf_1}T^{s*}_{j f_2})  + (T^v \leftrightarrow T^s)   ,\qquad\, A^{i\bar{j}}=0, \nonumber\\
    B^{ij}_{1+2}=&\frac{1}{3 M^2} (T^{v}_{i f_1}T^{v*}_{jf_2})(T^{s*}_{if_1}T^{s}_{j f_2})  + (T^v \leftrightarrow T^s)   ,\qquad\, B^{i\bar{j}}=0, \nonumber\\
    C^{ij}_{1+2}=&0 ,\qquad\, C^{i\bar{j}}_{1+2}=\frac{1}{3 M^2}  (T^{s*}_{i f_1}T^s_{i f_2})(T^v_{j f_2} T^{v*}_{j f_1})+ (T^v \leftrightarrow T^s),\nonumber\\
    D^{ij}_{1+2}=& -\frac{2}{3 M^2}  (T^{s*}_{i f_1}T^s_{j f_2})(T^v_{i f_2} T^{v*}_{j f_1})+ (T^v \leftrightarrow T^s),\qquad\, D^{i\bar{j}}_{1+2}=-\frac{1}{3 M^2}  (T^{s*}_{i f_1}T^s_{j f_2})(T^v_{i f_2} T^{v*}_{j f_1})+ (T^v \leftrightarrow T^s),\nonumber\\
    E^{ij}_{1+2}=&0 ,\qquad\, E^{i\bar{j}}_{1+2}=-\frac{1}{3 M^2}  (T^{s*}_{i f_1}T^{s*}_{j f_2})(T^v_{i f_1} T^{v}_{j f_2})+ (T^v \leftrightarrow T^s),\nonumber\\
    F^{ij}_{1+2}=&-F^{i\bar{j}}_{1+2}=\frac{1}{6 M^2}  (T^{s*}_{i f_1}T^{s*}_{j f_2})(T^v_{i f_2} T^{v}_{j f_1})+ (T^v \leftrightarrow T^s)
    \label{eq:4ferm_TvTs}
\end{align}

\bibliographystyle{apsrev4-1_title}
\bibliography{biblio}
\end{document}